\documentclass[aps,prb,superscriptaddress,footinbib,floatfix,twocolumn]{revtex4-2}
\usepackage{graphicx}
\usepackage{multirow}
\usepackage{color}
\usepackage{amsmath}
\usepackage{amsfonts}
\usepackage{amssymb}
\usepackage{graphicx}
\graphicspath{{Figures/}}
\usepackage{epstopdf}
\usepackage{empheq}
\usepackage{float}
\usepackage{cases}
\usepackage{mathtools}
\usepackage{dcolumn}
\usepackage{bbold}
\usepackage{bm}
\usepackage[T1]{fontenc}
\usepackage{gensymb}

\usepackage[dvipsnames]{xcolor}
\usepackage[colorlinks]{hyperref}
\hypersetup{
colorlinks=True,
linkbordercolor=White,
linkcolor=BrickRed,
citecolor=Blue,	 
}

\DeclarePairedDelimiter\ket{\lvert}{\rangle}
\DeclarePairedDelimiter\braket{\langle}{\rangle}

\renewcommand\vec[1]{\boldsymbol{#1}}

\begin{document}

\title{Dynamics of hopping-based spin manipulation in germanium heterostructures}

\author{Ana Sempere-Sanchis}
\email{ana.semperesanchis@cea.fr}
\affiliation{Univ. Grenoble Alpes, CEA, IRIG-MEM-L\_Sim, F-38000, Grenoble, France}

\author{Biel Martinez}
\email{biel.martinezidiaz@cea.fr}
\affiliation{Univ. Grenoble Alpes, CEA, Leti, F-38000, Grenoble, France}

\author{Yann-Michel Niquet}
\email{yniquet@cea.fr}
\affiliation{Univ. Grenoble Alpes, CEA, IRIG-MEM-L\_Sim, F-38000, Grenoble, France}

\date{\today}

\begin{abstract}
Electrical manipulation of hole-spin qubits through hopping between neighboring quantum dots offers a promising route toward fast, low-frequency spin control in Ge/GeSi heterostructures. In this approach, spin rotations arise from the mismatch between the effective spin precession axes in adjacent dots, while the large electric dipole associated with interdot charge transfer enables strong electrical driving. Here, we investigate the dynamics of this manipulation scheme by solving the time-dependent Schrödinger equation for a realistic Ge/GeSi double quantum dot and control sequence. We assess the validity of the static description based on the gyromagnetic $g$-matrices of the individual dots and determine how the resulting rotation angle and axis depend on the hopping dynamics, including the interdot transfer velocity and the dwell times in each dot. We further investigate the impact of slow, quasi-static charge noise associated with charge trapping and motion at the GeSi/gate-stack interface. Our results provide insight into the dynamical requirements and noise sensitivity of hopping-based spin manipulation, and establish guidelines for implementing fast and robust electrical control of Ge/GeSi hole-spin qubits.
\end{abstract}

\maketitle

\section{Introduction}

Hole spin qubits in Ge/GeSi quantum dots have emerged as promising candidates for scalable quantum information processing \cite{Loss98,Scappucci20,Burkard2023Review,Fang2023Review,Stano22}. Significant experimental progress has been made in recent years, notably with the achievement of fast, high-fidelity single- and two-qubit gates \cite{Hendrickx20b,Hendrickx20,Hendrickx21,Hendrickx2024,Wang2024,Massai26,Ivlev2026} on increasingly complex device architectures with ten to eighteen qubits \cite{Valentin25,Dijkema26}. Singlet-triplet qubits \cite{jirovec_Freqs_ST-Ge,Saezmollejo25,Tsoukalas2026}, coherent spin shuttling \cite{vanRiggelen-Doelman2024,Ademi2026} and quantum simulation \cite{Wang2023,farina2025,Jirovec2026} have as well been demonstrated on this platform. Several assets of Ge/GeSi heterostructures are, indeed, particularly attractive. First, the intrinsic spin-orbit coupling in the valence band of semiconductors \cite{Winkler03} enables all-electrical spin manipulation \cite{Maurand16,Watzinger18,Camenzind22}, without the need for extrinsic magnetic-field gradients. Second, the high crystalline quality and the clean interfaces achieved in epitaxially grown Ge/GeSi heterostructures reduce the level of disorder and noise in the vicinity of the qubits, providing a favorable environment for coherent spin control \cite{Sammak19}. Finally, the small effective mass of holes in Ge enables the operation of large quantum dots, relaxing constraints on device dimensions and potentially simplifying device design and fabrication.

A widely used approach for electrical spin manipulation is electric-dipole spin resonance (EDSR) \cite{Rashba03,Kato03,Golovach06,Nowack07,Bulaev2007,Crippa18,Watzinger18,Hendrickx20}, whereby an oscillating electric field resonant with the Zeeman splitting drives spin rotations through spin-orbit-mediated coupling between the orbital and spin degrees of freedom. This calls for a complex electronics able to deliver radio-frequency pulses with variable frequency and duration on demand \cite{Vandersypen2017}. In this context, reducing the Zeeman splittings in the $<100$\,MHz range both extends the spin coherence times \cite{Hendrickx2024} and enables manipulation using baseband electronics, thereby reducing the complexity and power requirements of the control hardware. However, conventional EDSR schemes face an intrinsic limitation at such low Larmor frequencies: the Rabi frequency generally scales with the driving frequency \cite{Golovach06,Bulaev2007,Venitucci18}, making fast spin manipulation increasingly challenging.

An alternative approach is to manipulate hole spins through electrically driven hopping between neighboring quantum dots \cite{Wang2024,Unseld2025} in a sparse architecture (where a given qubit is surrounded by empty quantum dots and the holes are brought together only for two-qubit gates \cite{Ivlev2025,Ivlev2026}). In this scheme, the spin rotations essentially arise from the mismatch of the precession axes in the quantum dots between which the hole is hopping. The key advantage is the large effective spin-electric dipole moment associated with charge transfer between neighboring dots, which can provide a strong coupling to electrical control signals and enables fast spin rotations even in the low-frequency regime. This makes hopping-based spin manipulation particularly appealing for Ge/GeSi hole-spin qubits, combining the benefits of low-frequency operation with efficient all-electrical baseband control.

The mismatch between the precession axes in neighboring quantum dots can arise from non-intentional disorder or result from wave function engineering. We have discussed both options in Ref.~\cite{Martinez2026b}, and have shown how squeezing neighboring dots along orthogonal directions enables fast, deterministic rotations robust to realistic levels of disorder. The spin rotation angle achieved by a back-and-forth shuttle between neighboring quantum dots was computed from ``static'' considerations on the gyromagnetic $g$-matrices of the dots, thus neglecting the dynamical aspects of the hopping. In this work, we solve the time-dependent Schr\"odinger equation for a realistic double quantum dot (DQD) layout and control sequence. We discuss the conditions in which the methodology introduced in Ref.~\cite{Martinez2026b} holds, and how the actual angle and axis of rotation depend on the parameters of this sequence (hopping velocity and time spent in each quantum dot). We also discuss the fidelity of the rotations in the presence of slow, quasi-static charge noise due to the trapping/release or motion of a charge at the GeSi/gate stack interface.

We introduce the computational methodology in Section~\ref{sec:methodology}, then discuss the dynamics of spin manipulation in Section~\ref{sec:results}, and finally the impact of quasi-static charge noise in Section~\ref{sec:noise}.

\section{Methodology} 
\label{sec:methodology}

In this section, we introduce the protocol for spin manipulation by hopping, the test device and the methodology for time-dependent simulations.

\subsection{Protocol}

\begin{figure*}[t]
\centering
\includegraphics[width=0.98\textwidth]{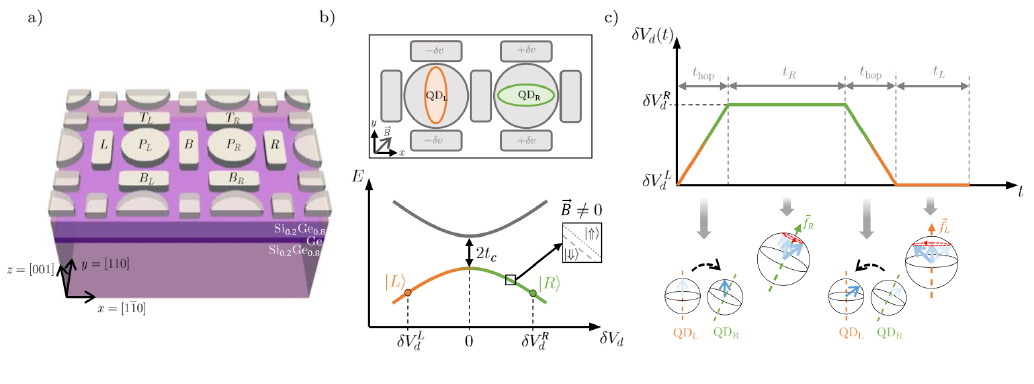}
\caption{(a) The array of Ge hole spin qubits. GeSi is shown in light purple, Ge in dark purple, and the aluminum gates in gray. (b) Top view of a pair of orthogonally squeezed dots and its energy spectrum as a function of detuning. (c) Detuning pulse sequence applied for the manipulation protocol, with the Bloch spheres illustrating the dynamics of the spin in the left and right dots.}
\label{fig:dev_prot}
\end{figure*}

Spin manipulation by hopping takes advantage of the (intentional or incidental) mismatch between the precession axes in neighboring quantum dots (see Fig.~\ref{fig:dev_prot}) \cite{Wang2024}. A spin precessing around the unit vector $\vec{u}_L$ in the ``left'' dot $\text{QD}_L$ indeed starts to precess around a different vector $\vec{u}_R$ when shuttled to the ``right'' dot $\text{QD}_R$; it thus undergoes a polar rotation when brought back to $\text{QD}_L$, which depends on the time spent in $\text{QD}_R$ and on the angle $\alpha\in[0,\pi]$ between $\vec{u}_L$ and $\vec{u}_R$, characterized by the direction cosine
\begin{equation}
    \cos\alpha=\vec{u}_L\cdot\vec{u}_R\,.
    \label{eq:cosalpha}
\end{equation}
In addition, the hops must be adiabatic with respect to charge excitations so that the carrier transits through the ground spin doublet, but diabatic enough with respect to spin so that the latter is essentially ``frozen'' during the shuttles. The hopping time $t_\text{hop}$ must thus be small enough compared to the Larmor periods $T_{L,R}=1/f_{L,R}$ (with $f_L$ and $f_R$ the Larmor frequencies of the left and right dots), but large enough with respect to $h/\Delta E$, where $\Delta E=2t_c$ is the tunneling gap (and $t_c$ the tunnel coupling between the dots). The shuttles can be cycled in order to accumulate rotation; the elementary operation $U$ achieved by each back-and-forth shuttle depends on $\alpha$, $t_\text{hop}$, and on the times $t_L$ and $t_R$ spent in the left and right dots between the hops. If $t_\text{hop}\ll T_\text{L,R}$, $U$ is, in the lab frame, the product $R_{\vec{u}_L}(\varphi_L)R_{\vec{u}_R}(\varphi_R)$ of a rotation of angle $\varphi_R=2\pi f_Rt_R$ around $\vec{u}_R$ and a rotation of angle $\varphi_L=2\pi f_Lt_L$ around $\vec{u}_L$, hence a rotation $R_{\vec{u}}(\beta)$ of angle $\beta\in[0, 2\pi[$ around $\vec{u}$, with \cite{NielsenChuang2010}:
\begin{subequations}
\label{eq:rot}
\begin{align}
    \cos\frac{\beta}{2}&=\cos\frac{\varphi_L}{2}\cos\frac{\varphi_R}{2}-\sin\frac{\varphi_L}{2}\sin\frac{\varphi_R}{2}\cos\alpha \label{eq:cosbeta} \\
    \vec{u}\sin\frac{\beta}{2}&=\sin\frac{\varphi_L}{2}\cos\frac{\varphi_R}{2}\vec{u}_L+\cos\frac{\varphi_L}{2}\sin\frac{\varphi_R}{2}\vec{u}_R \nonumber \\
    &\qquad+\sin\frac{\varphi_L}{2}\sin\frac{\varphi_R}{2} \vec{u}_L\times\vec{u}_R\,.
\end{align}
\end{subequations}
In the Bloch sphere of the left dot (where $\vec{u}_L\equiv\vec{z}$), this operation can always be decomposed as a rotation $R_{\vec{v}}(\theta)$ of angle $\theta$ around an equatorial axis $\vec{v}$ followed by a rotation $R_{\vec{z}}(\phi)$ of angle $\phi$ around $\vec{z}$. The angle $\theta\in[0,\pi]$ fulfills 
\begin{equation}
    \cos\frac{\theta}{2}=\sqrt{\cos^2\frac{\varphi_R}{2}+\sin^2\frac{\varphi_R}{2}\cos^2\alpha}
    \label{eq:thetamix}
\end{equation}
while 
\begin{equation}
    \phi=\varphi_L+2\gamma 
\end{equation}
with
\begin{equation}
    \gamma=\text{atan}_2\left(\sin\frac{\varphi_R}{2}\cos\alpha,\cos\frac{\varphi_R}{2}\right)
    \label{eq:phi}
\end{equation}    
where the function $\text{atan}_2(y,x)\in ]-\pi,\pi]$ returns the azimuthal angle of the point with coordinates $(x,y,0)$. The coordinates $(\cos\varphi_v,\sin\varphi_v,0)$ of $\vec{v}$ are related to those $(\sin\theta_u\cos\varphi_u,\sin\theta_u\sin\varphi_u,\cos\theta_u)$ of $\vec{u}$, and to those $(\sin\alpha\cos\psi,\sin\alpha\sin\psi,\cos\alpha)$ of $\vec{u}_R$ by \footnote{The axis $\vec{v}$ is undefined if $\varphi_R=0\,[2\pi]$ as $\theta=0$ (the spin rotates around the $z$ axis).}:
\begin{subequations}
\label{eq:vs}
\begin{align}
  \varphi_v&=\varphi_u-\frac{1}{2}\varphi_L-\gamma \\
  &=\psi-\gamma\text{ if }\sin\frac{\varphi_R}{2}>0 \\
  &=\psi-\gamma+\pi\text{ if }\sin\frac{\varphi_R}{2}<0\,.
\end{align}
\end{subequations}

The angles $\theta$ and $\varphi_v$ are thus independent of $t_\mathrm{L}$ (as free precession in the left dot does not change the polar coordinate in this Bloch sphere); $\theta$ is maximum ($\theta=2\alpha$) when $t_R=T_R/2$ (thus $\varphi_R=\pi$) \footnote{This statement holds when $\alpha<\pi/2$. More generally, $\theta$ reaches a maximum $2\min(\alpha,\pi-\alpha)$ when $t_R=(n+\tfrac{1}{2})T_R$ where $n$ is any integer ($\varphi_R=\pi\,[2\pi]$).}. If the spin completes half a precession in each dot before being transferred to the other ($\varphi_L=\varphi_R=\pi$), $\phi=0\,[2\pi]$ and each back-and-forth shuttle results in a rotation of angle $\theta=2\alpha$ around the axis parallel to $\vec{u}_R\times\vec{u}_L$ of the equatorial plane of the Bloch sphere of the left dot. 

In the linear response regime, the vectors $\vec{u}_L$ and $\vec{u}_R$ can be expressed as a function of the gyromagnetic $g$-matrices $g_L$ and $g_R$ of the left and right dots \cite{Crippa18,Venitucci18,Martinez2026b}. The Hamiltonian of the hole in the left or right dot is indeed
\begin{equation}
    H_{L/R}=\frac{1}{2}\mu_B\vec{\sigma}\cdot g_{L/R}\vec{B}=\frac{h}{2}\vec{f}_{L/R}\cdot\vec{\sigma}
\end{equation}
where $\mu_B$ is the Bohr magneton, $\vec{B}$ is the magnetic field, $\vec{\sigma}=(\sigma_x,\sigma_y,\sigma_z)$ is the vector of Pauli matrices, and
\begin{equation}
\vec{f}_{L/R}=\mu_Bg_{L/R}\vec{B}/h
\label{eq:gmatrix}
\end{equation}
are the Larmor vectors. The Larmor frequencies are thus $f_{L/R}=|\vec{f}_{L/R}|$ and the precession axes are $\vec{u}_{L/R}=\vec{f}_{L/R}/f_{L/R}$. We emphasize, nevertheless, that the $g$-matrices and Larmor vectors depend on a choice of spin basis states $\ket{\uparrow}$ and $\ket{\downarrow}$ for the Hamiltonian, so that the angle $\alpha$ between $\vec{u}_L$ and $\vec{u}_R$ is meaningless if the basis states of $\text{QD}_L$ and $\text{QD}_R$ are not defined consistently. We discuss in Appendix \ref{app:model} how to align the basis sets of the two dots and compute the $g$-matrices $g_L$ and $g_R$ accordingly (also see Ref.~\cite{Martinez2026b}).

A finite angle $\alpha$ may result from (uncontrolled) disorder or from (controlled) wave function engineering \cite{Martinez2026b}. In particular, the two dots can be squeezed in orthogonal directions (e.g. along $x$ for $\text{QD}_L$ and $y$ for $\text{QD}_R$) so that the in-plane effective $g$-factors are different. In such a situation the angle $\alpha$ between the Larmor vectors is usually optimal when the magnetic field is aligned near $\vec{x}\pm\vec{y}$ \cite{Martinez2026b}. Squeezing can be achieved by tuning the bias on side gates, or by designing elliptical plunger gates that shape the potential of the dots (the major axes of these elliptical gates being orthogonal in neighboring dots). In this work, we control the shape of the dots by tuning the bias of the gates (which is more versatile for the present purposes).

\subsection{Device}
\label{sec:device}

We thus perform numerical simulations of the hopping manipulation protocol for hole spin qubits in the DQD shown in Fig.~\ref{fig:dev_prot}a. This device is the same as in Ref.~\cite{Martinez2026b} but with a unit cell that comprises two QDs. It consists of a heterostructure with a thick Ge$_{0.8}$Si$_{0.2}$ buffer, a 16-nm-thick Ge well and finally a 50-nm-thick Ge$_{0.8}$Si$_{0.2}$ barrier on top. The biaxial strains in the Ge well are therefore $\varepsilon_{xx}=\varepsilon_{yy}=-0.61\%$ and $\varepsilon_{zz}=0.45\%$ \cite{Mauro25}. We also include in the simulations the small inhomogeneous strains imprinted by the differential thermal contraction of the materials when the device is cooled down \cite{Abadillo2023}. The 20-nm-thick aluminium gates are distributed on two levels separated from each other and from the heterostructure by 7\,nm of Al$_2$O$_3$: the barrier gate $B$ and side gates $L$, $R$, $B_L$, $B_R$, $T_L$ and $T_R$ on the lower level, and the 100-nm-diameter plunger gates $P_L$ and $P_R$ on the upper level. The distance between the center of the plunger gates is $d=180$\,nm. $P_L$ and $P_R$ (with bias $V_L$ and $V_R$) primarily control the chemical potentials of $\text{QD}_L$ and $\text{QD}_R$, while $B$ (with bias $V_B$) tunes the tunnel coupling between the dots. Finally, the side gates control the couplings with other quantum dots and can be used to squeeze $\text{QD}_L$ and $\text{QD}_R$. Note that this array is intended to be operated with sparse filling, with all the nearest neighbors of $\text{QD}_L$ and $\text{QD}_R$ empty.

\subsection{Electronic structure and time-dependent simulations}
\label{sec:2QD}

We calculate the strains in the above DQD with a finite-differences solver of the continuum elasticity equations, and the potential $V_t(\vec{r})$ created by the gates with a finite-volumes solver of Poisson's equation \cite{martinez2022hole,Abadillo2023,Mauro25}. We next compute the first $N$ single-hole wave functions $\ket{\chi_n}$ in these strains and potential with a finite-differences discretization of the Luttinger-Kohn (LK) Hamiltonian \cite{Luttinger55,Luttinger56,Winkler03,KP09}. Material parameters are taken from Ref.~\cite{Abadillo2023}. Solving the time-dependent Schr\"odinger equation (TDSE) on the finite-differences grid, which contains $>10^6$ degrees of freedom, would, however, be unnecessarily time-consuming. Instead, we solve the TDSE in the basis of the $N$ computed single-hole wave functions $\ket{\chi_n}$ along the lines of Refs.~\cite{MRodriguez2025,MRodriguez2026}.

For given (fixed) potentials on the barrier and side gates, we thus expand the Hamiltonian as:
\begin{align}
    H(\delta V_L,\delta V_R)&=H_0+e\delta V_LD_L+e\delta V_RD_R \nonumber \\
    &\qquad+\sum_{\nu\in\{x,y,z\}}B_\nu M_\nu\,,
    \label{eq:H2QD}
\end{align}
where $H_0$ is the $N\times N$ matrix of the LK Hamiltonian at some reference bias point $(V_L=V_L^0,V_R=V_R^0)$, $D_G\equiv\partial V_t(\vec{r})/\partial V_G$ ($G\in\{L,R\}$) is the matrix of the derivative of the total potential $V_t(\vec{r})$ with respect to the gate voltage $V_G$, and $M_\nu\equiv\partial H_\text{LK}/\partial B_\nu$ is the matrix of the derivative of the LK Hamiltonian $H_\text{LK}$ with respect to the component $B_\nu$ of the magnetic field. The voltages $\delta V_L=V_L-V_L^0$ and $\delta V_R=V_R-V_R^0$ are measured with respect to the reference bias point. Note that $H_0$ is, by design, diagonal if the basis states $\ket{\chi_n}$ are computed at that reference bias point. The above expansion is complete in $\delta V_L$ and $\delta V_R$ if the electrostatics is linear (which is the case here) \footnote{$D_\text{G}$ is then the potential created by a bias $V_\text{G}=1$\,V with all other gates grounded.}, but misses second order ($\propto B_\mu B_\nu$) corrections. The latter are, however, negligible at the small in-plane magnetic fields $B\lesssim 50$\,mT we apply in this work.

In the simplest picture, the uncoupled DQD is described by the ground-state orbitals $\{\ket{L\uparrow},\ket{L\downarrow}\}$ and $\{\ket{R\uparrow},\ket{R\downarrow}\}$ of the left and right dots \cite{Benito2017}. These orbitals are split by the magnetic field into $\{\ket{L\Uparrow},\ket{L\Downarrow}\}$ and $\{\ket{R\Uparrow},\ket{R\Downarrow}\}$ states (where $\ket{\Uparrow}$ and $\ket{\Downarrow}$ are generally mixtures of $\ket{\uparrow}$ and $\ket{\downarrow}$). Their energies $\varepsilon_{L\sigma}$ and $\varepsilon_{R\sigma}$ ($\sigma\in\{\Uparrow,\Downarrow\}$) thus depend on the bias voltages and magnetic field. These orbitals are hybridized by the tunnel coupling $t_c$ between the dots and anti-cross. This opens a gap $\Delta=2t_c$ between the bonding and anti-bonding states at zero detuning ($\varepsilon_L=\varepsilon_R$) and magnetic field (see Fig.~\ref{fig:dev_prot}b). We can thus extract $t_c$ from the spectrum of the Hamiltonian \eqref{eq:H2QD}. For a given (tentative) $(V_L^0,V_R^0)$, we first identify a ``pure detuning axis'' in the charge stability diagram of the DQD: we look for a line $(\delta V_L=a_L\delta V_d,\delta V_R=-a_R\delta V_d)$ [with $a_L^2+a_R^2=1$] such that the operator $D_d=a_LD_L-a_RD_R$ has two opposite pairs of eigenvalues $\pm\alpha_d$ in the minimal $N=4$ basis set at that bias point \footnote{The eigenvalues of $D_d$ are indeed twofold degenerate due to time-reversal symmetry.}. The corresponding eigenvectors of $D_d$ are the left and right orbitals $\ket{L\sigma}$ and $\ket{R\sigma}$, detuned symmetrically along that line by $\delta\varepsilon_{L/R}=\pm e\alpha_d\delta V_d$. The coefficients $a_L$ and $a_R$ can be computed as \cite{Kalo2026}
\begin{subequations}
\label{eq:alphaLR}
\begin{align}
a_L&=\pm\frac{\text{Tr}\,D_R}{\sqrt{\text{Tr}^2\,D_L+\text{Tr}^2\,D_R}} \\
a_R&=\pm\frac{\text{Tr}\,D_L}{\sqrt{\text{Tr}^2\,D_L+\text{Tr}^2\,D_R}}
\end{align}
\end{subequations}
with $\text{Tr}$ the trace. We fix the signs such that $a_L>0$ and the left dot is the ground-state when $\delta V_d \ll 0$. The Hamiltonian along the detuning axis is therefore:
\begin{equation}
    H(\delta V_d)=H_0+e\delta V_d D_d+\sum_{\nu\in\{x,y,z\}}B_\nu M_\nu\,.
\end{equation}
We then look for the position $\delta V_d^0$ of the zero detuning point (the minimal splitting $\Delta_{14}=E_4-E_1$, with $E_n$ the eigenenergies of the above Hamiltonian), and update $V_L^0\to V_L^0+a_L\delta V_d^0$ and $V_R^0\to V_R^0-a_R\delta V_d^0$. We next recompute $N=4$ wave functions at that new bias point and iterate until $\delta V_d^0\approx 0$. The converged $(V_L^0,V_R^0)$ is chosen as the reference zero detuning point, and the tunnel coupling $t_c=\Delta_{14}/2$ calculated as half the gap at that point. We finally recompute all matrices ($H_0$, $D_d$ and $M_\nu$) in a larger $N>4$ basis set to allow for accurate explorations of large $\delta V_d$'s ($N=50$ to $128$ depending on the application).

The left dot $\text{QD}_L$ is defined at bias $\delta V_d=\delta V_d^L<0$ and the right dot $\text{QD}_R$ at bias $\delta V_d=\delta V_d^R>0$. The TDSE for the hole is then solved as explained in Ref.~\cite{MRodriguez2026}. For a back-and-forth shuttle, the hole is first transferred from the left to the right dot by a linear ramp $\delta V_d(t)$ going from $\delta V_d(0)=\delta V_d^L$ to $\delta V_d(t_\text{hop})=\delta V_d^R$ over time $t_\text{hop}$ (see Fig.~\ref{fig:dev_prot}c) \footnote{We discretize the ramps with different time steps/mV depending on the shuttling velocity. For instance, for $t_c=107\,\mu$eV and $t_\text{hop}=2$\,ns, we use 250 time steps/mV. The free precessions in the left and right dots are trivial and solved with a single time step.}. The spin is then left freely precessing for time $t_R$ in the right dot before being brought back to the left dot by the opposite ramp, and left precessing again for time $t_L$. We compute the evolution $\ket{L\Downarrow(t)}$ and $\ket{L\Uparrow(t)}$ of the ground and excited spin states $\{\ket{L\Uparrow},\ket{L\Downarrow}\}$ of the left dot and characterize the spin transformation by the matrix:
\begin{equation}
    U=\begin{pmatrix}
    \braket{L\Uparrow|L\Uparrow(T)} & \braket{L\Uparrow|L\Downarrow(T)} \\
    \braket{L\Downarrow|L\Uparrow(T)} & \braket{L\Downarrow|L\Downarrow(T)}
    \end{pmatrix}\,,
    \label{eq:U}
\end{equation}
where $T=2t_\text{hop}+t_L+t_R$. This matrix is unitary if the evolution does not leak outside the initial $\{\ket{L\Uparrow},\ket{L\Downarrow}\}$ subspace.

\section{Results}
\label{sec:results}

In this section, we first illustrate the manipulation protocol, then discuss the conditions for adiabatic in charge but diabatic in spin hops, and the actual rotation axis and angle achieved as a function of $t_\text{hop}$, $t_L$ and $t_R$.

\subsection{Proof of concept}
\label{sec:POC}

We illustrate this manipulation protocol around the reference (zero detuning) point $V_L^0=-45.56$\,mV, $V_R^0=-80.53$\,mV and $V_B^0=-25$\,mV ($V_\text{BL}^0=V_\text{TL}^0=-25$\,mV, $V_\text{BR}^0=V_\text{TR}^0=25$\,mV and all other gates grounded). The tunnel coupling at that point is $t_c=107$\,$\mu$eV ($t_c/h=25.91$\,GHz). The left dot is defined at $\delta V_d=-10$\,mV ($V_L=-52.70$\,mV, $V_R=-73.53$\,mV) and the right dot at $\delta V_d=10$\,mV ($V_L=-38.42$\,mV, $V_R=-87.54$\,mV). The left dot is almost circular (its dimensions are $\ell_x=\sqrt{\braket{x^2}-\braket{x}^2}=22.74$\,nm and $\ell_y=\sqrt{\braket{y^2}-\braket{y}^2}=21.01$\,nm), while the right dot is squeezed along $y$ ($\ell_x=21.96$\,nm and $\ell_y=16.12$\,nm). As a consequence, the $g$-matrices of the left and right dots are \cite{Venitucci18}\footnote{These $g$-matrices are expressed in the device axes $x=[1\bar{1}0]$, $y=[110]$, and $z=[001]$ for the magnetic field, and in the $\ket{\uparrow}\equiv\ket{+\tfrac{3}{2}}$, $\ket{\downarrow}\equiv\ket{-\tfrac{3}{2}}$ basis set for the left dot, where $\ket{\pm\tfrac{3}{2}}$ is the representative of the ground doublet whose real part of the $j_z=\pm\tfrac{3}{2}$ envelope is maximum (see Ref.~\cite{Kalo2026} and Appendix~\ref{app:model}). The basis for the right dot is aligned on the basis of the left dot as described in Appendix~\ref{app:model}.}:
\begin{subequations}
\label{eq:gmatrices}
\begin{align}
    g_L&=\begin{pmatrix}
        0.139 & 0 & -0.015 \\
        0 & -0.140 & 0 \\
        0.041 & 0 & 13.776
    \end{pmatrix} \\
    g_R&=\begin{pmatrix}
        0.070 & 0 & 0.008 \\
        0 & -0.176 & 0 \\
        -0.047 & 0 & 13.786
    \end{pmatrix}\,.
\end{align}
\end{subequations}
The effective $g$-factors $g_x^*=|g\vec{x}|=\sqrt{|g_{xx}|^2+|g_{zx}|^2}$ and $g_y^*=|g\vec{y}|=|g_{yy}|$ are almost equal in the quasi-circular left dot, but $g_y^*>g_x^*$ in the squeezed right dot, as expected from the model of Refs.~\cite{Michal21,martinez2022hole,Abadillo2023,Mauro25}. The non-zero $g_{zx}$ results from the coupling between the in- and out-of-plane motions of the hole in the non-separable potential of the gates \cite{martinez2022hole}, and from the effects of the shear strains induced by the differential thermal contraction of the materials upon cool down \cite{Abadillo2023}. We set $B=25$\,mT along $\vec{x}+\vec{y}$, so that
\begin{subequations}
\label{eq:flarmor}
\begin{align}
    \vec{f}_L&=\mu_Bg_L\vec{B}/h=(34.39, -34.64, 10.14)\,\text{MHz} \\
    \vec{f}_R&=\mu_Bg_R\vec{B}/h=(17.32, -43.55, -11.63)\,\text{MHz}
\end{align}
\end{subequations}
and $f_L=49.85$\,MHz, $f_R=48.28$\,MHz, $\alpha=34.41^\circ$ \footnote{As discussed in Refs.~\cite{Winkler03} and \cite{MRodriguez2026}, the time-dependent hole wave functions are the conjugates of the electron wave functions (and were computed as such), which implies that the hole Hamiltonian is the opposite and conjugate of the electron Hamiltonian. The $g$-matrices of Eqs.~\eqref{eq:gmatrices} are, however, computed using the Luttinger-Kohn Hamiltonian introduced in Ref.~\cite{Luttinger56}, which is simply the opposite of the electron Hamiltonian and misses the complex conjugation. Therefore, the $\vec{y}$ components of $\vec{f}_L$ and $\vec{f}_R$ shall in principle be multiplied by $-1$, which does not, however, change $\alpha$.}.

\begin{figure}[t]
\centering
\includegraphics[width=0.98\columnwidth]{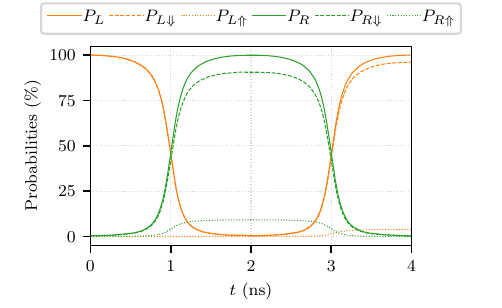}
\caption{Probability $P_{D\sigma}=|\braket{D\sigma|\psi(t)}|^2$ to be in the $\ket{D\sigma}\in\{\ket{L\Uparrow},\ket{L\Downarrow},\ket{R\Uparrow},\ket{R\Downarrow}\}$ state as a function of time $t$, for a back-and-forth shuttle between the left and right dots ($t_\text{hop}=2$\,ns and $t_L=t_R=0$\,ns). The initial state is $\ket{\psi(t=0)}=\ket{L\Downarrow}$. $P_L=P_{L\Uparrow}+P_{L\Downarrow}$ and $P_R=P_{R\Uparrow}+P_{R\Downarrow}$ are the probabilities to be in the left and right dot (ground-state doublets).}
\label{fig:ev-probs}
\end{figure}

We first discuss the dynamics of a simple back-and-forth hop without free precession in the left and right dots ($t_\text{hop}=2$\,ns, $t_L=t_R=0$). We solve the TDSE in a basis of $N=50$ states starting from the ground-state $\ket{\psi(t=0)}=\ket{L\Downarrow}$. We plot in Fig.~\ref{fig:ev-probs} the probabilities $P_{L\sigma}=|\braket{L\sigma|\psi(t)}|^2$ and $P_{R\sigma}=|\braket{R\sigma|\psi(t)}|^2$ to be in the ground left and right spin orbitals, as well as the total probabilities $P_L=P_{L\Uparrow}+P_{L\Downarrow}$ and $P_{R}=P_{R\Uparrow}+P_{R\Downarrow}$ to be in the left and right dots \footnote{More precisely, the probability to be in the left and right dot subspaces. We emphasize that the $\ket{L\Uparrow}$, $\ket{L\Downarrow}$, $\ket{R\Uparrow}$ and $\ket{R\Downarrow}$ states do not form a complete (nor strictly orthogonal) basis; the sum $P_{L\Uparrow}+P_{L\Downarrow}+P_{R\Uparrow}+P_{R\Downarrow}$ is thus typically smaller than 1.}. The hole hops rather abruptly from the left to the right dot while passing through the zero detuning point at $t\approx 1$\,ns (and vice-versa at $t\approx 3$\,ns). The $\ket{L\Downarrow}$ state then transforms into a mixture of $\ket{R\Uparrow}$ and $\ket{R\Downarrow}$ as a result of the mismatch between the precession axes of the two dots. The final state back into the left dot remains a mixture of $\ket{L\Uparrow}$ and $\ket{L\Downarrow}$ as the back-and-forth shuttle is not strictly diabatic with respect to spin. It is, nevertheless, adiabatic with respect to charge (the final state at $T=2t_\text{hop}$ negligibly leaks outside the $\{\ket{L\Uparrow},\ket{L\Downarrow}\}$ subspace). Diabaticity in charge and spin will be further discussed in the next section.

\begin{figure}[t]
\centering
\includegraphics[width=0.98\columnwidth]{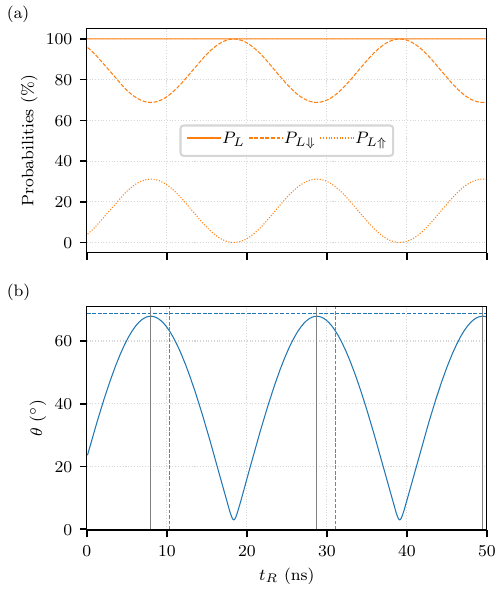}
\caption{(a) Probability $P_{L\Uparrow}$, $P_{L\Downarrow}$ and $P_L=P_{L\Uparrow}+P_{L\Downarrow}$ as a function of the free precession time $t_R$ in the right dot, for a back-and-forth shuttle between the dots ($t_\text{hop}=2$\,ns). The initial state is $\ket{\psi(t=0)}=\ket{L\Downarrow}$. (b) Mixing angle $\theta$ as a function of $t_R$ for the same back-and-forth shuttle. The horizontal dotted blue line is the expected maximum $\theta=2\alpha$. The vertical dashed gray lines are the expected positions of these maxima ($\varphi_R=2\pi f_Rt_R=\pi\,[2\pi]$), and the solid lines are the actual positions.}
\label{fig:proof-concept}
\end{figure}

For the same $t_\text{hop}=2$\,ns, we plot in Fig.~\ref{fig:proof-concept}a the probabilities $P_{L\sigma}(T=2t_\text{hop}+t_R)$ to end up in the $\ket{L\Uparrow}$ and $\ket{L\Downarrow}$ states as a function of the free precession time $t_R$ in the right dot (still starting from $\ket{\psi(t=0)}=\ket{L\Downarrow}$). The sum $P_L(T)=P_{L\Uparrow}(T)+P_{L\Downarrow}(T)$ is greater than $99.999986\%$ whatever $t_R$, further highlighting the excellent adiabaticity with respect to charge. Writing (up to global phase)
\begin{equation}
    \ket{\psi(T)}=\cos\frac{\theta}{2}\ket{L\Downarrow}+e^{i\varphi}\sin\frac{\theta}{2}\ket{L\Uparrow}\,,
    \label{eq:qbit-state}
\end{equation}
we can extract the mixing angle $\theta$ from the probability $P_{L\Downarrow}(T)=\cos^2(\theta/2)$. This mixing angle is plotted as a function of $t_R$ in Fig.~\ref{fig:proof-concept}b. It is actually the same angle as defined in Eq.~\eqref{eq:thetamix}. As expected from this equation, $\theta$ oscillates with $t_R$ and reaches $\approx 2\alpha$ when the spin makes (about) half a precession in the right dot (or, more generally, a half-integer number of precessions). However, $\theta$ remains smaller than $2\alpha$ and peaks slightly earlier than expected from the condition $\varphi_R=2\pi f_Rt_R=\pi\,[2\pi]$. It does not reach zero either (and bottoms out earlier than expected from the condition $\varphi_R=2\pi f_Rt_R=0\,[2\pi]$). This results again from non-diabatic spin shuttling. As shown by Fig.~\ref{fig:ev-probs}, the hole is in the right dot as soon as $t\gtrsim t_\text{hop}/2$ and until $t\approx t_\text{hop}+t_R+t_\text{hop}/2$, which effectively offsets $t_R$ by $\delta t_R\approx t_\text{hop}$ (as well as $t_L$ by the same amount). Moreover, the spin precesses around a varying axis all the way from one dot to the other, which cannot be completely cancelled by free precession in the right dot. As a consequence, arbitrarily small rotations can not be achieved by hopping. Finally, there are approximations in the calculation of the $g$-matrices of the two dots (thus in the angle $\alpha$) discussed in Appendix~\ref{app:model}. In particular, the hole may also undergo Rashba spin-orbit interactions while tunneling, which further tilt the precession axes. They are, however, expected to be very small in such Ge heterostructures due to the large bandgap between the heavy-hole and light-hole states \cite{Marcellina17,Terrazos21,Bosco21b,Rodriguez2023,MRodriguez2025}. Overall, the corrections to Eqs.~\eqref{eq:rot}--\eqref{eq:vs} appear limited at this $t_\text{hop}$, which validates the methodology introduced in Ref.~\cite{Martinez2026b} and Appendix~\ref{app:model} to calculate the angle $\alpha$ from the $g$-matrices of the dots. 

\begin{figure}[t]
\centering
\includegraphics[width=0.98\columnwidth]{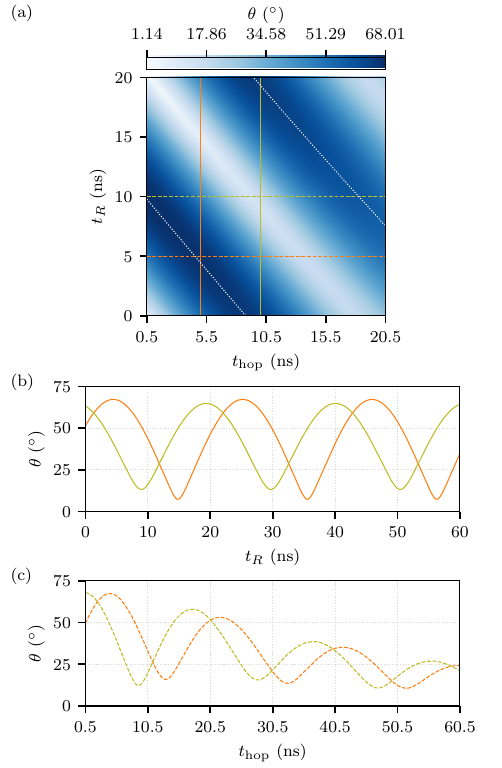}
\caption{(a) Mixing angle $\theta$ as a function of $t_\text{hop}$ and $t_R$ for a back-and-forth shuttle between the dots. The white dotted lines connect the maxima of the oscillations along the $t_R$ axis. (b) Mixing angle $\theta$ as a function of $t_R$ along the vertical, solid orange ($t_\text{hop}=5$\,ns) and green ($t_\text{hop}=10$\,ns) lines in (a). (c) Mixing angle $\theta$ as a function of $t_\text{hop}$ along the horizontal, dashed orange ($t_R=5$\,ns) and green ($t_R=10$\,ns) lines in (a).}
\label{fig:spin-manip}
\end{figure}

We finally plot in Fig.~\ref{fig:spin-manip}a the mixing angle $\theta$ as a function of $t_\text{hop}$ and $t_R$. As discussed above, $\theta$ oscillates with $t_R$ for fixed $t_\text{hop}$ (Fig.~\ref{fig:spin-manip}b). It also exhibits damped oscillations as a function of $t_\text{hop}$ (at fixed $t_R$) resulting from the increasingly adiabatic precession of the spin around the varying Larmor vector while tunneling (Fig.~\ref{fig:spin-manip}c). In principle, $\theta$ should tend to zero when $t_\text{hop}\to\infty$ and the spin moves fully adiabatically between the dots. The white dotted lines connect the maxima $\theta^\text{max}(t_\text{hop})$ of the oscillations along the $t_R$ axis. A significant fraction of the optimal mixing angle $\theta^\text{max}=2\alpha$ can be achieved for hopping times $t_\text{hop}<10$\,ns. However, the shuttling velocity $v_\text{hop}\propto 1/t_\text{hop}$ will ultimately be limited by the control electronics or the charge diabaticity (leakage outside the computational subspace). We investigate these limitations in more detail in the next section.

\subsection{Role of tunnel coupling and shuttling velocity}

For Eqs.~\eqref{eq:rot}--\eqref{eq:vs} to hold, and in order to maximize the mixing angle $\theta$ for a given $\alpha$, the shuttling velocity should be large enough to achieve spin diabaticity without compromising charge adiabaticity \cite{Liu2026}. In this section, we discuss the balance between these two conditions for different tunnel couplings.

Fast shuttles can give rise to Landau-Zener transitions across the tunneling gap (during which the hole actually stays in the same dot). The probability of such a transition is, for a single hop \cite{Landau1932,Zener1932,Wittig2005}:
\begin{equation}
    P_\text{LZ}=e^{-2\pi\Gamma}\text{ with }\Gamma=\frac{t_c^2}{2\hbar e\alpha_d v_\text{hop}}\,,
\end{equation}
with $v_\text{hop}=|\Delta V_d|/t_\text{hop}$ the shuttling velocity and $\Delta V_d=\delta V_d^R-\delta V_d^L$ the difference between the left and right dot detunings. $P_\text{LZ}$ is thus expected to rise with increasing $v_\text{hop}$, and to drop when opening the barrier between the dots (increasing $t_c$). 

We illustrate these trends for two different tunnel couplings $t_c=10$\,$\mu$eV ($V_B=-10$\,mV) and $t_c=107$\,$\mu$eV ($V_B=-25$\,mV, same as before). The left and right dots are defined at $\delta V_d^R=-\delta V_d^L=2$\,mV in the first case ($\alpha=33.02^\circ$) and $\delta V_d^R=-\delta V_d^L=10$\,mV in the second ($\alpha=34.41^\circ$). Indeed, closing the barrier narrows the anti-crossing (whose width is $\propto t_c$), so that the detunings needed to achieve well defined (``non-overlapping'' \footnote{Non-overlapping left and right dots is not a mandatory requirement for the shuttling protocol. Yet minimizing the overlap usually helps maximizing the angle $\alpha$ between the Larmor vectors of the dots. As a matter of fact, $\alpha$ is only $30.12^\circ$ at $t_c=107$\,$\mu$eV for $\delta V_d^R=-\delta V_d^L=3$\,mV. Given that $\theta\lesssim 2\alpha$, this would call for 4 back-and-forth shuttles (instead of 3) to complete a $\pi$ pulse.}) left and right dots can be decreased.

\begin{figure}[t]
\centering
\includegraphics[width=0.98\columnwidth]{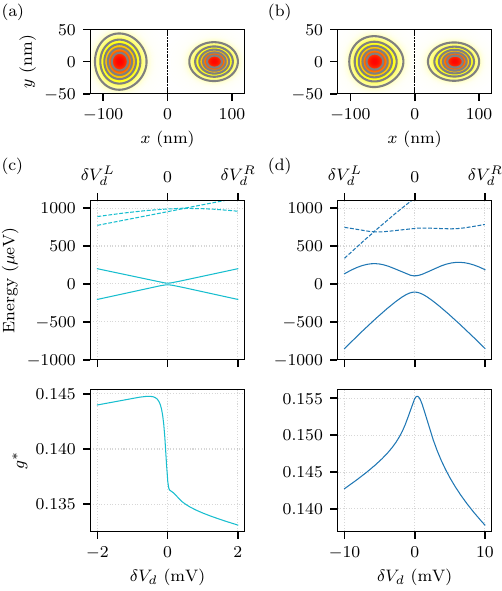}
\caption{(a, b) Maps of the squared orbitals (arbitrary units) of the left and right dots in the $(xy)$ plane at $z=0$ (middle of the well), and (c, d) energy spectrum of the DQD (at zero magnetic field) and effective $g$-factor $g^*$ as a function of detuning for (a, c) a small tunnel coupling $t_c=10$\,$\mu$eV and (b, d) a large tunnel coupling $t_c=107$\,$\mu$eV.}
\label{fig:wf-gfactor}
\end{figure}

We plot in Fig.~\ref{fig:wf-gfactor} maps of the left and right ground-state orbitals in the $(xy)$ plane, as well as the energy spectrum and the effective $g$-factor $g^*$ of the DQD as a function of $\delta V_d$. The orbitals get slightly more (resp. less) elongated along the $x$ (resp. $y$) axis when the barrier is opened. This may be corrected by tuning the top and bottom side gates, although it becomes increasingly difficult to squeeze the left dot along $x$ as the barrier is lowered. The dots also move toward each other, so that the detuning lever arm is smaller for $t_c=107$\,$\mu$eV ($\alpha_d=0.074$) than for $t_c=10$\,$\mu$eV ($\alpha_d=0.101$). The spectrum at $t_c=10$\,$\mu$eV exhibits a textbook anti-crossing between the ground left and right orbitals, while the spectrum at $t_c=107$\,$\mu$eV displays a more complex pattern of avoided crossings with higher-lying excited states, promoted by the larger detunings and the overall compression of the spectrum at lower barrier height. This is particularly visible on the second, anti-bonding branch; yet the ground bonding branch also shows noticeable curvature even at large $|\delta V_d|$, a fingerprint of the significant admixture with excited orbitals. The effective $g$-factor remains larger in $\text{QD}_L$ than in $\text{QD}_R$ at $t_c=10$\,$\mu$eV for this orientation of the magnetic field ($\vec{B}\parallel\vec{x}+\vec{y}$). It behaves differently, however, for small and large $t_c$. In particular, $g^*$ jumps abruptly through the narrow anti-crossing at $\delta V_d=0$ when $t_c=10$\,$\mu$eV, and is weakly dependent on $\delta V_d$ in the left and right dots. Conversely, $g^*$ shows a wide peak around zero detuning when $t_c=107$\,$\mu$eV, where it is even larger than the effective $g$-factors of $\text{QD}_L$ and $\text{QD}_R$. This results from strong ``magneto-tunneling'' effects (dependence of the tunnel coupling on the magnetic field \cite{Rodriguezmena2025}), especially sensitive at large $t_c$. The width of the main peak or transition is $\propto t_c$ as is the width of the anti-crossing, but for $t_c=107$\,$\mu$eV the $g$-factors show significant variations all the way from the left to the right dot due to the more extensive mixing with excited states. We further discuss the diabaticity with respect to charge and spin in the next two paragraphs. 

\subsubsection{Adiabaticity in charge}

The charge adiabaticity condition sets an upper bound $v_\text{hop}^\text{max}$ for the hopping velocity. We quantify the adiabaticity in charge by
\begin{align}
    P_\text{ad}&=\frac{1}{2}\text{Tr}\,U^\dagger U \nonumber \\
    &=\frac{1}{2}\left[\left(|U_{11}|^2+|U_{21}|^2\right)+\left(|U_{12}|^2+|U_{22}|^2\right)\right]
\end{align}
where $U$ is the transformation \eqref{eq:U}. $P_\text{ad}=1$ if $U$ is unitary (both $\ket{L\Uparrow}$ and $\ket{L\Downarrow}$ transform into the original $\{\ket{L\Uparrow},\ket{L\Downarrow}\}$ subspace after one back-and-forth shuttle), and $P_\text{ad}<1$ if there is leakage outside this subspace.

\begin{figure}[t]
\centering
\includegraphics[width=0.98\columnwidth]{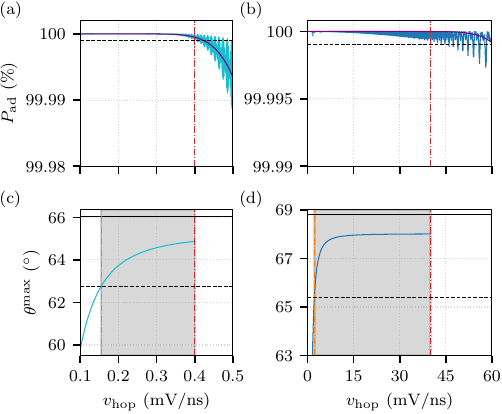}
\caption{(a, b) Adiabaticity in charge $P_\text{ad}$ and (c, d) maximum mixing angle $\theta^\text{max}$ as a function of the hopping velocity $v_\text{hop}$, for (a, c) $t_c=10$\,$\mu$eV and (b, d) $t_c=107$\,$\mu$eV. The horizontal, dashed black line on panels (a) and (b) is the threshold $P_\text{ad}=99.999\%$, and the vertical, dash-dotted red lines on all panels are the maximum velocity $v_\text{hop}^\text{max}$ such that $P_\text{ad}>99.999\%$ whatever $v_\text{hop}<v_\text{hop}^\text{max}$. The solid purple lines on panels (a) and (b) are the Landau-Zener formula ${\bar P}_\text{ad}\sim 1-2P_\text{LZ}$. The horizontal, solid black line on panels (c) and (d) is the reference $\theta^\text{max}=2\alpha$; the horizontal, dashed black line is the threshold $\theta^\text{max}=0.95(2\alpha)$, and the vertical, dash-dotted orange lines are the minimal velocity $v_\text{hop}^\text{min}$ such that $\theta^\text{max}>0.95(2\alpha)$. Hops between the dots are reasonably diabatic in spin but adiabatic in charge within the shaded range of $v_\text{hop}$.}
\label{fig:adiab-diab}
\end{figure}

$P_\text{ad}$ is plotted as a function of $v_\text{hop}$ in Figs.~\ref{fig:adiab-diab}a ($t_c=10$\,$\mu$eV) and \ref{fig:adiab-diab}b ($t_c=107$\,$\mu$eV). The free precession times are $t_L=t_R=0$ in both cases. The horizontal dashed line is a threshold $P_\text{ad}=99.999\%$. $P_\text{ad}$ exhibits oscillations due to Landau-Zener-St\"uckelberg-Majorana interferences between the backward and forward hops \cite{Landau1932,Zener1932,Stuckelberg1932,Majorana1932,Petta2010,Ivakhnenko2023}, whose baseline ${\bar P}_\text{ad}$ indeed decreases with increasing $v_\text{hop}$. For $t_c=10$\,$\mu$eV, the trends match the expectations of the Landau-Zener formula for a single back-and-forth shuttle, ${\bar P}_\text{ad}\sim 1-2P_\text{LZ}$. ${\bar P}_\text{ad}$ decreases much slower for $t_c=107$\,$\mu$eV than for $t_c=10$\,$\mu$eV, yet faster than expected from the Landau-Zener formula, due to the intricate pattern of avoided crossings with higher-lying orbitals discussed above (see Fig.~\ref{fig:wf-gfactor}d). We define the maximum velocity $v_\text{hop}^\text{max}$ such that $P_\text{ad}>99.999\%$ whatever $v<v_\text{hop}^\text{max}$, and find $v_\text{hop}^\text{max}=0.4$\,mV/ns for $t_c=10$\,$\mu$eV and $v_\text{hop}^\text{max}=40$\,mV/ns for $t_c=107$\,$\mu$eV. This corresponds to minimal hopping times $t_\text{hop}^\text{min}=\Delta V_d/v_\text{hop}^\text{max}=0.5$\,ns for $t_c=107$\,$\mu$eV but $t_\text{hop}^\text{min}=10$\,ns for $t_c=10$\,$\mu$eV (despite the smaller $\Delta V_d$). The hopping velocity may, however, be practically limited to the $\lesssim 10$\,mV/ns range by the control electronics (actual $t_\text{hop}^\text{min}\gtrsim 2$\,ns at $t_c=107$\,$\mu$eV) \cite{Wang2024}.

\subsubsection{Diabaticity in spin}

The spin diabaticity condition sets a lower bound $v_\text{hop}^\text{min}$ for the hopping velocity. To assess spin diabaticity, we plot the maximum mixing angle $\theta^\text{max}$ as a function of the shuttling velocity $v_\text{hop}$ in Figs.~\ref{fig:adiab-diab}c ($t_c=10$\,$\mu$eV) and \ref{fig:adiab-diab}d ($t_c=107$\,$\mu$eV). We restrict ourselves to the range $v_\text{hop}<v_\text{hop}^\text{max}$ where shuttling is adiabatic in charge. For $t_c=107$\,$\mu$eV, the angle $\theta^\text{max}$ is thus plotted along the white dotted lines of Fig.~\ref{fig:spin-manip}a.

For large $t_c=107$\,$\mu$eV, $\theta^\text{max}$ reaches a plateau where spin shuttling appears fully diabatic. The angle $\theta^\text{max}=68.01^\circ$ at $v_\text{hop}=v_\text{hop}^\text{max}$ compares very well to the angle $2\alpha=68.82^\circ$ estimated from the $g$-matrices of the two dots. The residual discrepancy is due to the approximations made in the calculation of $\alpha$ discussed in Appendix~\ref{app:model}. The horizontal dashed black line on Fig.~\ref{fig:adiab-diab}d is a (somewhat arbitrary) threshold $\theta^\text{max}>0.95(2\alpha)$, reached when $v_\text{hop}>v_\text{hop}^\text{min}=2.26$\,mV/ns ($t_\text{hop}<t_\text{hop}^\text{max}=8.85$\,ns). On the plateau the rotation angle and axis are more resilient to fluctuations of the tunnel coupling $t_c$.

\begin{table}
\begin{tabular}{lrrr}
\toprule
& \multicolumn{1}{r}{$t_c=10$\,$\mu$eV} & \multicolumn{1}{r}{$t_c=35$\,$\mu$eV} & \multicolumn{1}{r}{$t_c=107$\,$\mu$eV} \\
\hline
$\Delta V_d$ (mV) & 4 & 8 & 20 \\
\hline
$\alpha$ ($^\circ$) & 33.02 & 33.90 & 34.41 \\
\hline
$v_\text{hop}^\text{max}$ (mV/ns) & 0.4 & 4.9 & 40 \\
$t_\text{hop}^\text{min}$ (ns) & 10 & 1.6 & 0.5 \\
\hline
$v_\text{hop}^\text{min}$ (mV/ns) & 0.16 & 0.76 & 2.26 \\
$t_\text{hop}^\text{max}$ (ns) & 25 &  10.49 & 8.85 \\
\botrule
\end{tabular}
\caption{Difference $\Delta V_d$ between the left and right dots detunings, angle $\alpha$ between the Larmor vectors of the two dots, maximum hopping velocity $v_\text{hop}^\text{max}$ (minimum hopping time $t_\text{hop}^\text{min}=\Delta V_d/v_\text{hop}^\text{max}$) for charge adiabaticity, and minimum hopping velocity $v_\text{hop}^\text{min}$ (maximum hopping time $t_\text{hop}^\text{max}=\Delta V_d/v_\text{hop}^\text{min}$) for spin diabaticity as a function of the tunnel coupling $t_c$. The magnetic field $B=25$\,mT is oriented along $\vec{x}+\vec{y}$.}
\label{tab:vhop}
\end{table}

For small $t_c=10$\,$\mu$eV however, $\theta^\text{max}$ does not reach such a plateau. Spin shuttling thus exhibits a sizable degree of non-diabaticity over the whole range $v_\text{hop}<v_\text{hop}^\text{max}$, even though $\theta^\text{max}$ still exceeds $95\%$ of the expected $2\alpha=66.04^\circ$ once $v_\text{hop}>v_\text{hop}^\text{min}=0.16$\,mV/ns. Actually, $\theta^\text{max}$ is larger at small $v_\text{hop}$ for $t_c=10$\,$\mu$eV than for $t_c=107$\,$\mu$eV -- namely spin diabaticity improves faster with increasing $v_\text{hop}$. As an illustration, the angle $\theta^\text{max}$ is only $\approx 37^\circ$ at $v_\text{hop}=0.5$\,mV/ns and $\approx 25^\circ$ at $v_\text{hop}=0.3$\,mV/ns for $t_c=107$\,$\mu$eV. This can be understood from Fig.~\ref{fig:wf-gfactor}. Indeed, the effective $g$-factor (and precession axes) switch rather abruptly (over $\delta V_d^*\lesssim 0.5$\,mV) when $t_c=10$\,$\mu$eV as the tunnel anti-crossing is very narrow. As a consequence, the actual switching time $t_\text{hop}^*=\delta V_d^*/v_\text{hop}$ is very short, which promotes spin diabaticity. Conversely, the transition is much wider and smoother for $t_c=107$\,$\mu$eV, which calls for a larger $v_\text{hop}$ to effectively freeze the spin. 

Therefore, a small $t_c$ primarily limits the maximum hopping velocity $v_\text{hop}^\text{max}$, but may not significantly reduce the optimal rotation angles. However, a large $t_\text{hop}^\text{min}$ comparable with half the Larmor periods (as is the case for $t_c=10\,\mu$eV) compromises the tunability of the rotations or makes them unnecessarily long (since the effective $t_L$ and $t_R$ are offset by $t_\text{hop}$ as discussed above and in Section~\ref{sec:quantumgates}). It may also expose the spin to more dephasing noise around the zero detuning point where $\partial g^*/\partial V_d$ is large, and increase the sensitivity to the hopping pulse shape and fluctuations of $t_c$ (as the rotation angle is still significantly dependent on $t_\text{hop}$ and $t_c$). Conversely, large $t_c$ typically call for faster minimal hopping velocities $v_\text{hop}^\text{min}$ to ensure good spin diabaticity, which will ultimately be limited by the bandwidth of the control electronics. Given a target, control velocity $v_\text{hop}^0$, the tunnel coupling should, therefore, ideally be tuned so that $v_\text{hop}^\text{min}<v_\text{hop}^0<v_\text{hop}^\text{max}$. We provide, for reference, the values of $v_\text{hop}^\text{min}$, $v_\text{hop}^\text{max}$ (and $t_\text{hop}^\text{min}$, $t_\text{hop}^\text{max}$) calculated in this DQD for different tunnel couplings $t_c$ in Table~\ref{tab:vhop}. The exact values however depend on the geometry of the dots. Also note that $v_\text{hop}^\text{min}$ (but not $v_\text{hop}^\text{max}$) is expected to scale linearly with the magnetic field amplitude, since the spin dynamics during the hops primarily depends on the products $f_{L/R}t_\text{hop}$. Increasing the magnetic field can thus rapidly close the window between $v_\text{hop}^\text{min}$ and $v_\text{hop}^\text{max}$ at small $t_c$ (namely at $B\approx 60$\,mT for $t_c=10$\,$\mu$eV). Conversely, decreasing the magnetic field widens this window, at the price of longer Larmor precession times $T_L$ and $T_R$ (thus longer manipulation times $t_L$ and $t_R$).

\subsection{Quantum gates}
\label{sec:quantumgates}

In this section, we characterize the operation $U$ achieved by a single back-and-forth hopping between the left and right dots. We work in the lab frame, where the operation resulting from $N_\text{hop}$ identical back-and-forth hops is simply $U_\text{lab}(N_\text{hop})=U^{N_\text{hop}}$ assuming unitarity (charge adiabaticity).

Any unitary operation $U$ in the $\{\ket{L\Uparrow},\ket{L\Downarrow}\}$ subspace can be mapped onto a rotation of angle $\beta$ around an axis $\vec{u}=(\sin\theta_u\cos\varphi_u,\sin\theta_u\sin\varphi_u,\cos\theta_u)$ of the Bloch sphere of the left dot. To work out these parameters, we first factor a global phase $\eta$ from $U=e^{i\eta}U^\prime$ so that $U^\prime\in\text{SU}(2)$ (namely, $e^{2i\eta}=\det U$ so that $\det U^\prime=1$), then identify $U^\prime$ to the canonical form of a rotation in this group:
\begin{align}
    R_{\vec{u}}(\beta)&=e^{-i\frac{\beta}{2}\vec{u}\cdot\vec{\sigma}} \nonumber \\
    &=\begin{pmatrix}
        \cos\frac{\beta}{2}-i\sin\frac{\beta}{2}\cos\theta_u &
        -i\sin\frac{\beta}{2}\sin\theta_u e^{-i\varphi_u} \\
        -i\sin\frac{\beta}{2}\sin\theta_u e^{i\varphi_u} &
        \cos\frac{\beta}{2}+i\sin\frac{\beta}{2}\cos\theta_u
    \end{pmatrix}\,.
    \label{eq:rot-matrix}
\end{align}
The solution $\beta\in[0,2\pi]$, $\theta_u\in[0,\pi]$ and $\varphi_u\in]-\pi,\pi]$ is not, however, unique because $U^\prime$ is defined up to a sign ($\eta$ is defined modulo $\pi$). The original operation $U$ can, therefore, be associated to both $R_{\vec{u}}(\beta)$ and $R_{-\vec{u}}(2\pi-\beta)=-R_{\vec{u}}(\beta)$ as the Bloch sphere does not keep track of global phase factors. To lift this degeneracy for a given $t_\text{hop}$, we choose $\eta$ such that $\beta$ is minimal when $t_L\to 0$ and $t_R\to 0$, and proceed by continuity in the $(t_L,t_R)$ plane. The angles $\beta$, $\theta_u$ and $\varphi_u$ are then given by:
\begin{subequations}
\begin{align}
    \beta&=2\arccos(\text{Re}\,U_{11}^\prime) \label{eq:rot_ang} \\
    \theta_u&=\arccos\left(-\frac{\text{Im}\,U_{11}^\prime}{\sin(\beta/2)}\right) \label{eq:polar_ang} \\
    \varphi_u&=\text{arg}\left(\frac{iU_{21}^\prime}{\sin(\beta/2)\sin(\theta_u)}\right)\,. \label{eq:azim_ang}
\end{align}
\end{subequations}
We can then compare $\beta$ and $\vec{u}$ with the expectations from Eqs.~\eqref{eq:rot} assuming fully diabatic spin shuttles.

Yet the matrix $U$ defined by Eq.~\eqref{eq:U} is, in general, not strictly unitary due to the (small) leakage outside the computational subspace $\{\ket{L\Uparrow},\ket{L\Downarrow}\}$ ($P_\text{ad}<1$). Therefore, we extract the rotation parameters on the unitary operation closest to $U$. For that purpose, we first perform a singular value decomposition
\begin{equation}
    U=MDN^\dagger
\end{equation}
where $M$ and $N$ are complex unitary matrices, and $D$ is a real diagonal matrix such that $\tfrac{1}{2}\text{Tr}\,D^2=\tfrac{1}{2}\text{Tr}\,U^\dagger U=P_\text{ad}$ ($D$ is the identity if $U$ is unitary). The relevant closest unitary is then \footnote{Namely, $\hat{U}=MN^\dagger$ is the unitary that minimizes $||\hat{U}-U||$.}
\begin{equation}
    U^\prime=e^{i\eta}MN^\dagger
    \label{eq:Uprime}
\end{equation}
where $\eta$ is again chosen so that $\det U^\prime=1$. The fidelity of the operation $U$ with respect to the rotation $R_{\vec{u}}(\beta)\equiv U'$, defined as \cite{Pedersen07b}
\begin{equation}
    \mathcal{F}=\frac{1}{6}\left(\text{Tr}\,U^\dagger U+|\text{Tr}\,R_{\vec{u}}^\dagger(\beta)U|^2\right)\,,
    \label{eq:Fidelity}    
\end{equation}
is then limited by the leakage. Indeed,
\begin{equation}
    \mathcal{F}=\frac{1}{6}\left(\text{Tr}\,D^2+\text{Tr}^2\,D\right)\approx P_\text{ad}
    \label{eq:FPad}
\end{equation}
to first-order in the matrix elements $1-D_{11}$ and $1-D_{22}$.

\begin{figure*}[t]
\centering
\includegraphics[width=0.98\textwidth]{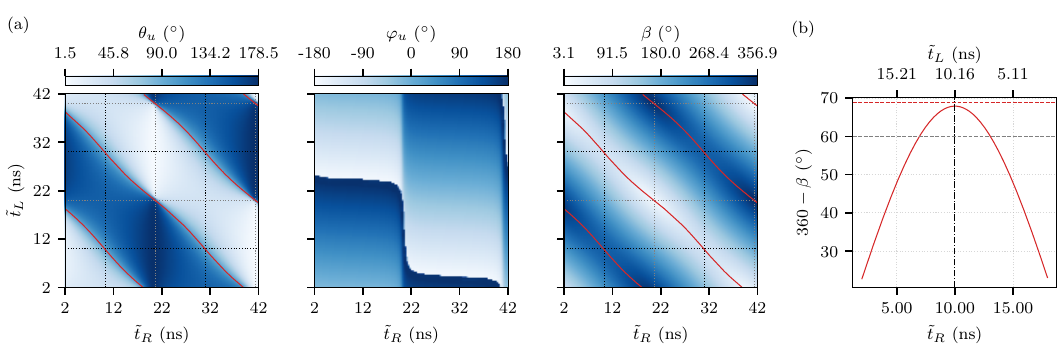}
\caption{(a) From left to right, polar angle $\theta_u$ and azimuthal angle $\varphi_u$ of the rotation axis $\vec{u}$, and angle of rotation $\beta$ as a function of the net dwell times $\tilde{t}_L=t_L+t_\text{hop}$ and $\tilde{t}_R=t_R+t_\text{hop}$ in the left and right dots. The red solid lines outline where the rotation axis $\vec{u}$ is in-plane. The dotted black lines on the map of $\theta_u$ and $\beta$ mark half-integer precessions in the left and right dots ($\tilde{\varphi}_L=2\pi f_L \tilde{t}_L=\pi\,[2\pi]$ or $\tilde{\varphi}_R=2\pi f_R \tilde{t}_R=\pi\,[2\pi]$). The dotted gray lines mark likewise full precessions ($\tilde{\varphi}_L=0\,[2\pi]$ or $\tilde{\varphi}_R=0\,[2\pi]$). The rotation is, therefore, expected to be maximum when two dotted black lines cross ($\beta\approx2\alpha$ or $2\pi-2\alpha$), and minimum when two dotted gray line cross ($\beta\approx 0$ or $2\pi$). (b) Plot of $\bar{\beta}=2\pi-\beta$ along the red line going through $(\tilde{t}_L=10.16,\,\tilde{t}_R=10.00)$\,ns. The horizontal dashed red line is the expected maximum $\bar{\beta}=2\alpha=68.82^\circ$, while the vertical dash-dotted black line is the position of the actual maximum $\bar{\beta}=67.89^\circ$. The horizontal dashed gray line is the target $\bar{\beta}=60^\circ$ for a $\pi$ pulse in three back-and-forth hops.}
\label{fig:rot-clean}
\end{figure*}

We illustrate this discussion with a map of $\beta$, $\theta_u$ and $\varphi_u$ as a function of the net dwell times $\tilde{t}_L=t_L+t_\text{hop}$ and $\tilde{t}_R=t_R+t_\text{hop}$ in Fig.~\ref{fig:rot-clean}a. As discussed in Section~\ref{sec:POC}, the substitutions $\varphi_L\to\tilde{\varphi}_L=2\pi f_L \tilde{t}_L$ and $\varphi_R\to\tilde{\varphi}_R=2\pi f_R \tilde{t}_R$ in Eqs.~\eqref{eq:rot} indeed account better for the net precession times in the left and right dots. The barrier is wide open ($t_c=107$\,$\mu$eV) and $v_\text{hop}=10$\,mV/ns, a speed compatible with current experimental setups \cite{Wang2024}, and achieving excellent charge adiabaticity and spin diabaticity (see Fig.~\ref{fig:adiab-diab}). The fidelity $\mathcal{F}$ is indeed greater than $99.9999\%$ over the whole map. The rotations are periodic in $\tilde{t}_L$ and $\tilde{t}_R$ (with periods $2T_L$ and $2T_R$, respectively, as spins are strictly invariant only by $4\pi$ rotations). The most relevant rotations are those whose axis $\vec{u}$ is in the equatorial plane of the Bloch sphere ($\theta_u=\pi/2$). Two rotations around orthogonal in-plane axes, or alternatively one such rotation combined with a $Z$-rotation (phase gate), indeed provide universal single-qubit control \cite{NielsenChuang2010}. According to Eq.~\eqref{eq:rot}, 
\begin{align}
\cos\theta_u&=\vec{z}\cdot\vec{u} \nonumber \\
&=\frac{1}{\sin\left(\beta/2\right)}\bigg(\sin\frac{\tilde{\varphi}_L}{2}\cos\frac{\tilde{\varphi}_R}{2} \nonumber \\
&\qquad+\cos\frac{\tilde{\varphi}_L}{2}\sin\frac{\tilde{\varphi}_R}{2}\cos\alpha\bigg)    
\label{eq:cthetau}
\end{align}
since the vector $\vec{u}_L\times\vec{u}_R$ is always in the equatorial plane of the Bloch sphere of the left dot where $\vec{u}_L\equiv\vec{z}$ and $\vec{z}\cdot\vec{u}_R=\cos\alpha$. The locus of in-plane rotations $\theta_u=\pi/2$ thus satisfies \footnote{This relation can also be derived from Eq.~\eqref{eq:phi} by solving $\phi=0\,[2\pi]$.}:
\begin{equation}
\sin\frac{\tilde{\varphi}_L}{2}\cos\frac{\tilde{\varphi}_R}{2}=-\cos\frac{\tilde{\varphi}_L}{2}\sin\frac{\tilde{\varphi}_R}{2}\cos\alpha\,.
\label{eq:inplane}
\end{equation}
The solutions are wiggly lines with average slope $-1$ in the $(\tilde{\varphi}_L,\tilde{\varphi}_R)$ plane, going through the points $(\tilde{\varphi}_L=n\pi,\tilde{\varphi}_R=m\pi)$ with $n+m$ even. They are $2\pi$-periodic along the $\tilde{\varphi}_L$ and $\tilde{\varphi}_R$ axes. Both the points of minimal rotation ($\tilde{\varphi}_L=0\,[2\pi]$ and $\tilde{\varphi}_R=0\,[2\pi]\implies\beta=0$ or $2\pi$) and maximal rotation ($\tilde{\varphi}_L=\pi\,[2\pi]$ and $\tilde{\varphi}_R=\pi\,[2\pi]\implies\beta=2\alpha$ or $2\pi-2\alpha$) are therefore expected to lie on these lines, which thus cover the entire range of possible rotation angles. The lines $\theta_u=\pi/2$ are shown in red on Fig.~\ref{fig:rot-clean}a. We plot in Fig.~\ref{fig:rot-clean}b the angle $2\pi-\beta$ along the line going through the point $(\tilde{\varphi}_L\approx\pi,\tilde{\varphi}_R\approx\pi)$, where it reaches a maximum at the shortest $\tilde{t}_L+\tilde{t}_R=20.2$\,ns [the rotations $R_{\vec{u}}(\beta)$ and $R_{-\vec{u}}(2\pi-\beta)$ being equivalent up to a sign as shown above]. The (small) deviations with respect to Eqs.~\eqref{eq:rot} (e.g., the red lines not going exactly through the intersection of the dotted gray or black lines of Fig.~\ref{fig:rot-clean}a) are due to the approximations on $\alpha$, $\tilde{t}_L$, $\tilde{t}_R$ and to the slight non-diabaticity of the hops with respect to spin.

The angle $\varphi_u$ increases linearly with $\tilde{t}_L$ (as expected when the spin is freely precessing in the Bloch sphere of the left dot). We indeed get from Eq.~\eqref{eq:rot}:
\begin{subequations}
\label{eq:upar}
\begin{align}
\varphi_u&=\psi+\frac{\tilde{\varphi}_L}{2}\text{ if }\sin\frac{\tilde{\varphi}_R}{2}>0 \\
&=\psi+\frac{\tilde{\varphi}_L}{2}+\pi\text{ if }\sin\frac{\tilde{\varphi}_R}{2}<0\,.
\end{align}
\end{subequations}
The periodic $2\pi$ jumps along the $\tilde{t}_L$ axis result from the constraint $\varphi_u\in]-\pi,\pi]$ (but can be removed by unfolding $\varphi_u$ in an extended range). $\varphi_u$ is also expected independent of $\tilde{t}_R$ except for $\pi$ phase shifts each time $\sin(\tilde{\varphi}_R/2)$ changes sign (every $\tilde{t}_R\approx 20$\,ns). The spin has then completed an integer number of precessions in $\text{QD}_R$ and the resulting $R_{\vec{u}}(\beta)$ is thus a rotation around the polar axis $\vec{z}$ of the Bloch sphere of $\text{QD}_L$ according to Eqs.~\eqref{eq:rot} and Fig.~\ref{fig:rot-clean}a ($\theta_u\to 0$ or $\pi$). $\varphi_u$ is therefore irrelevant at these points but shifts by $\pi$ as the rotation axis $\vec{u}$ emerges on the other half of the same meridian plane. We emphasize that $\varphi_u$ is defined up to a global shift that depends on the relative phase of the chosen $\ket{L\Uparrow}$ and $\ket{L\Downarrow}$ basis states (namely, a transformation $\ket{L\Uparrow}\to e^{i\delta\psi}\ket{L\Uparrow}$ changes $\psi\to\psi+\delta\psi$ and $\varphi_u\to\varphi_u+\delta\psi$).

For in-plane rotations, the angle $\beta$ can be modulated by moving along the red lines (see Fig.~\ref{fig:rot-clean}b). With the present $\alpha=34.41^\circ$, a $\pi$ pulse requires at least $N_\text{hop}=3$ back-and-forth hops between the dots. These hops must, however, feature the same $t_L$, $t_R$ and $t_\text{hop}$ so that the spin rotates around a consistent axis and $U_\text{lab}(N_\text{hop})=R_{\vec{u}}(N_\text{hop}\beta)$. They should thus target $\beta=60^\circ$ or $\beta=300^\circ$ (the horizontal dotted gray line in Fig.~\ref{fig:rot-clean}b). Possible solutions include $(\tilde{t}_L=13.64,\,\tilde{t}_R=6.95)$\,ns and $(\tilde{t}_L=6.76,\,\tilde{t}_R=13.05)$\,ns, which yield comparable gate times $T_\pi=3(\tilde{t}_L+\tilde{t}_R)\approx 60$\,ns \footnote{As discussed in Appendix~\ref{app:nhops}, the slope of the lines $\theta_u=\pi/2$ is, on average, also $\approx -1$ in the $(\tilde{t}_L,\tilde{t}_R)$ plane as $f_L\approx f_R$. Therefore, $\tilde{t}_L+\tilde{t}_R$ is roughly constant on these lines and independent of the angle of rotation $\beta$. If $f_L$ and $f_R$ are significantly different, one of the two solutions yields faster gate times.}. The corresponding, effective Rabi frequency $\nu=1/(2T_\pi)\approx 8.3$\,MHz is, therefore, a considerable fraction ($17\%$) of the Larmor frequency of the left dot, $f_L=49.85$\,MHz. Conventional, single dot EDSR hardly achieves $\nu/f_L$ in the percent range in strained Ge/GeSi heterostructures \cite{Valentin25} as the motion of the hole, and thus the net electric dipole of the transition, is far less extensive \footnote{The Rabi frequency is proportional (to lowest order) to the Larmor frequency for both conventional EDSR \cite{Rashba03,Kato03,Golovach06,Venitucci18} and manipulation by hopping (since $\varphi_{L/R}\propto f_{L/R}$).}. Spin manipulation by hopping thus allows for reasonable gate times down to low magnetic fields and Larmor frequencies. 

Nevertheless, the gradient of $\theta_u$, the polar angle of the axis of rotation, can be large along the lines $\theta_u=\pi/2$. Indeed, it can be shown from Eq.~\eqref{eq:cthetau} that in the $(\tilde{\varphi}_L,\tilde{\varphi}_R)$ plane
\begin{equation}
\left|\vec{\nabla}\theta_u\right|
  =\frac{\sqrt{\cos^4\frac{\beta}{2}+\cos^2\alpha}}{\left|\sin\beta\right|}
\label{eq:dthetaudphi}
\end{equation}
along these lines. In particular, 
\begin{equation}
\left|\vec{\nabla}\theta_u\right|=\frac{\sqrt{1+\cos^2\alpha}}{2\left|\sin\alpha\right|}
\end{equation}
when $\tilde{\varphi}_L=\tilde{\varphi}_R=\pi\,[2\pi]$ and the rotation is maximal ($|\cos(\beta/2)|=\cos\alpha$). As illustrated in Fig.~\ref{fig:rot-clean}a, the rotation axis can thus quickly draw close to the polar $z$ axis when moving away from the red lines ($\theta_u\to 0$ or $\pi$). This calls for a careful calibration of the pulse sequence to achieve perfectly in-plane rotations, especially for small $\alpha$'s. For that purpose, the probability $P_\Uparrow$ to be in the $\ket{\Uparrow}$ state can be monitored as a function of the number of hops $N_\text{hop}$ (starting from an initial $\ket{\Downarrow}$ state). According to Eq.~\eqref{eq:rot-matrix},
\begin{equation}
    P_\Uparrow(N_\text{hop})=\sin^2(\theta_u)\sin^2\frac{N_\text{hop}\beta}{2}\,.
\end{equation}
The angles $\beta$ and $\theta_u$ can thus be fitted to the oscillations of $P_\Uparrow$ (even though they may, practically, be damped by dephasing and relaxation). The axis of rotation is in the equatorial plane when the visibility $\sin^2(\theta_u)$ of these oscillations is maximum. The dwell time $\tilde{t}_L$ or $\tilde{t}_R$ can then be optimized jointly to meet this condition and reach the target $\beta$. We emphasize that a similar stringent resonance condition holds in conventional EDSR: an off-resonant drive moves the rotation axis out of the equatorial plane, all the more rapidly as the Rabi frequency is smaller ($\theta_u-\pi/2\approx\delta f/\nu$ to first-order in the detuning $\delta f=f_0-f_L$ of the drive frequency $f_0$ \footnote{This statement holds in the rotating frame; see following discussion about the manipulation by hopping in the rotating frame.}). The angle of rotation $\beta$ can, nevertheless, be controlled independently by the amplitude of the drive (unless there is a significant AC Stark effect \cite{MRodriguez2026}) or by the drive time. 

An alternative way to tune $\beta$ would be to increase $t_\mathrm{hop}$ in order to reduce spin diabaticity. Nevertheless, $t_L$ and $t_R$ would still need to be recalibrated to keep the rotation axis in-plane (as it also depends on $t_\text{hop}$, especially in the non-diabatic regime). In the rotating frame of the left dot, the operation achieved after a sequence of $N_\text{hop}$ hops is $U_\text{rot}(N_\text{hop})=R_{\vec{z}}(-2\pi N_\text{hop}f_LT)R_{\vec{u}}(N_\text{hop}\beta)$ with $T=t_L+t_R+2t_\text{hop}$ --- which can be cast as a single rotation $R_{\vec{u}^\prime}(\beta^\prime)$ using Eqs.~\eqref{eq:rot} \footnote{For that purpose, $\vec{u}_L$ must be sustituted with $\vec{z}$, $\varphi_L$ with $-2\pi N_\text{hop}f_LT$, $\vec{u}_R$ with $\vec{u}$ and $\varphi_R$ with $N_\text{hop}\beta$}. The dephasing $-2\pi N_\text{hop}f_LT$ accumulated during this operation can alternatively be cancelled by a phase gate ($Z$-rotation) after the sequence (i.e., by applying a voltage pulse changing the Larmor frequency $f_L$ by $\delta f_L$ for a time $\tau$ to further dephase by $2\pi\delta f_L\tau$) \cite{Wang2024}. Such a phase gate also provides two-axis control. Two-axis control can equally be achieved (in both frames) by shifting the whole pulse sequence by $\Delta t$, as is customary in conventional EDSR experiments. This indeed introduces an extra $R_{\vec{z}}(2\pi f_L\Delta t)$ rotation before the hops in the lab frame, and thus transforms the axis $\vec{u}^\prime\to R_{\vec{z}}(-2\pi f_L\Delta t)\vec{u}^\prime$ in the rotating frame.

\section{Effects of quasi-static charge noise}
\label{sec:noise}

In this section, we discuss the effects of quasi-static charge noise along the lines of Ref.~\cite{MRodriguez2026}. We assume that the number of hops $N_\text{hop}$ and the times $t_\text{hop}$, $t_L$ and $t_R$ have been calibrated for a target rotation, and examine the effects of the motion of a charge in the environment of the dots on the fidelity of this operation.

We consider two kinds of charge fluctuators. First, a neutral trap at the GeSi/Al$_2$O$_3$ interface may capture (or release) an electron from (to) a gate. Such a defect can be modeled as a point charge $\pm e$ at this interface. Second, a charge $q$ may move by a vector $\vec{d}$ along the GeSi/Al$_2$O$_3$ interface \cite{Martinez2022,Martinez24,Martinez2026,Shehata23}. The change of electric field can be modeled by a dipole $\vec{p}=q\vec{d}$ at this interface.

We compute the potential of the point charges (assumed positive here \footnote{The effects of negative charges are the same to lowest order in perturbation}) and dipoles with the Poisson solver \footnote{The potentials of the charges and dipoles are computed with all gates grounded.} and add it to the Hamiltonian~\eqref{eq:H2QD}. We consider the limit of quasi-static charge noise, where the dynamics of the traps is very slow compared to the duration of a back-and-forth hop. Consequently, we do not address the (rare) events in which a trap switches during the manipulation; instead, we focus on the effects of such a switch on subsequent operations. We thus assess the fidelity of the hopping protocol in the presence of a point charge or dipole at the GeSi/Al$_2$O$_3$ interface, with the times $t_\text{hop}$, $t_L$ and $t_R$ calibrated in the ``pristine'' device.

We note $U_0=R_{\vec{u}_0}(N_\text{hop}\beta_0)$ the rotation achieved in this pristine device [as obtained from Eq.~\eqref{eq:Uprime}], and $U$ the operation achieved in the defective device. We assess the fidelity of this operation (with respect to the target $U_0$) as \cite{Pedersen07b}
\begin{equation}
    \mathcal{F}(U)=\frac{1}{6}\left(\text{Tr}\,U^\dagger U+|\text{Tr}\,U_0^\dagger U|^2\right)\,.
\end{equation}
In principle, the matrix $U\equiv U_p$ should be computed in the same computational subspace $\{\ket{L\Uparrow},\ket{L\Downarrow}\}$ as in the pristine device. The ground-state doublet $\{\ket{L_d\Uparrow},\ket{L_d\Downarrow}\}$ of the defective device is, however, different. Therefore, $U_p$ may not be unitary (even though the charge transfers remain adiabatic) and the fidelity $\mathcal{F}_p=\mathcal{F}(U_p)$ does not only characterize how much the operation deviates from the target, but also how far the qubits are different. We quantify this leakage component as \footnote{This is the same definition as $1-P_\text{ad}$, which characterizes here the mismatch between the computational subspaces as the hops remain generally adiabatic in charge despite the disorder.}:
\begin{equation}
    \mathcal{L}=1-\frac{1}{2}\text{Tr}\,U_p^\dagger U_p\,.
\end{equation}
Therefore,
\begin{equation}
    1-\mathcal{F}_p=\frac{1}{3}\mathcal{L}+\frac{2}{3}\left(1-\frac{1}{4}\left|\text{Tr}\,U_0^\dagger U_p\right|^2\right)\,.
\end{equation}
Note that the second term is also affected by leakage [$1-\mathcal{F}_p\approx\mathcal{L}$ if the unitary closest to $U_p$ remains $U_0$; also see Eq.~\eqref{eq:FPad}]. Alternatively, we can compute the matrix $U\equiv U_d$ in the computational subspace $\{\ket{L_d\Uparrow},\ket{L_d\Downarrow}\}$ of the defective device. This matrix is (almost) unitary if the hops remain adiabatic in charge and is experimentally relevant if the left qubit is practically initialized and measured in this subspace. We maximize the real parts of $\braket{L\Uparrow|L_d\Uparrow}$ and $\braket{L\Downarrow|L_d\Downarrow}$ in order to fix the relative phases between the two computational subspaces. The fidelity $\mathcal{F}_d\equiv\mathcal{F}(U_d)$ then characterizes how much the operation differs from the target in the ``new'' computational subspace. We also extract from $U_d$ the drifts $\delta\beta=\beta-\beta_0$, $\delta\theta_u=\theta_u-\theta_{u0}$ and $\delta\varphi_u=\varphi_u-\varphi_{u0}$ of the angle and axis of rotation of a single hop. They are, nevertheless, very close to those extracted from the unitary closest to $U_p$ in the cases discussed below. If $U_d$ is unitary,
\begin{align}
    1-\mathcal{F}_d&\approx\frac{1}{6}(N_\text{hop}\delta\beta)^2 \nonumber \\
    &\qquad+\frac{2}{3}\sin^2\frac{N_\text{hop}\beta_0}{2}\left(\delta\theta_u^2+\sin^2\theta_{u0}\,\delta\varphi_u^2\right)
    \label{eq:Fddec}
\end{align}
to second order in $\delta\beta$, $\delta\theta_u$ and $\delta\varphi_u$.

\begin{figure}
    \centering
    \includegraphics[width=0.98\linewidth]{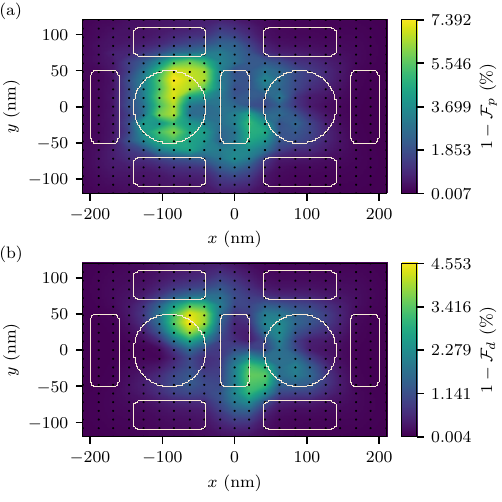}
    \caption{Infidelities (a) $1-\mathcal{F}_p$ and (b) $1-\mathcal{F}_d$ of a $\pi$ pulse as a function of the position of a charge $+e$ at the GeSi/Al$_2$O$_3$ interface ($t_c=107$\,$\mu$eV, $N_\text{hop}=3$, $t_\mathrm{hop}=2$\,ns, $\tilde{t}_L=6.76$\,ns and $\tilde{t}_R=13.05$\,ns). The sampled charge positions are marked by the black dots. The white lines outline the position of the gates.}
    \label{fig:pi-rot-charges}
\end{figure}

\begin{figure}
    \centering
    \includegraphics[width=0.98\linewidth]{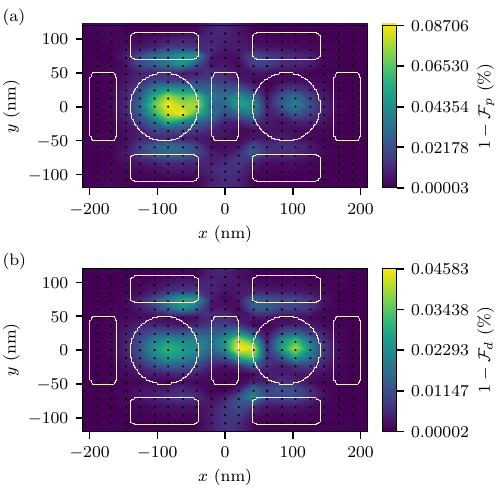}
    \caption{Infidelities (a) $1-\mathcal{F}_p$ and (b) $1-\mathcal{F}_d$ of a $\pi$ pulse as a function of the position of a dipole $\vec{p}=4\,e\text{.nm}\,\vec{y}$ at the GeSi/Al$_2$O$_3$ interface ($t_c=107$\,$\mu$eV, $N_\text{hop}=3$, $t_\mathrm{hop}=2$\,ns, $\tilde{t}_L=6.76$\,ns and $\tilde{t}_R=13.05$\,ns). The sampled dipole positions are marked by the black dots. The white lines outline the position of the gates.}
    \label{fig:pi-rot-dipoles}
\end{figure}

\begin{figure*}[t]
    \centering
    \includegraphics[width=0.98\linewidth]{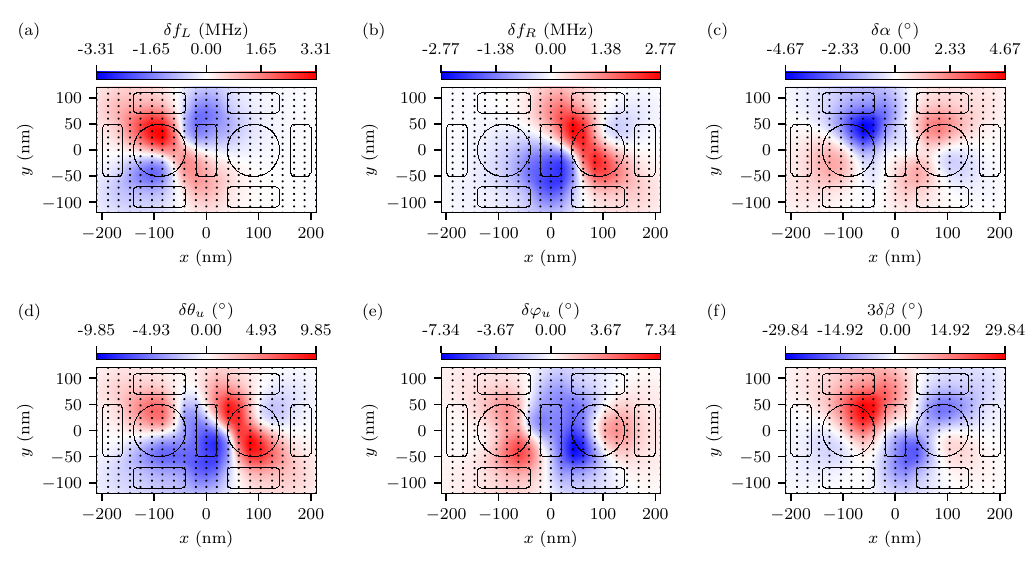}
    \caption{Variations (a) $\delta f_L=f_L-f_{L0}$, (b) $\delta f_R=f_R-f_{R0}$, (c) $\delta\alpha=\alpha-\alpha_0$, (d) $\delta\theta_u=\theta_u-\theta_{u0}$, (e) $\delta\varphi_u=\varphi_u-\varphi_{u0}$ and (f) $N_\mathrm{hop}\delta\beta$ with $\delta\beta=\beta-\beta_0$ as a function of the position of a charge $+e$ at the GeSi/Al$_2$O$_3$ interface. The sampled charge positions are marked by the black dots. The dark lines outline the position of the gates. The hopping parameters are the same as in Fig.~\ref{fig:pi-rot-charges}.}
    \label{fig:pi-rot-param-charges}
\end{figure*}

\begin{figure*}[t]
    \centering
    \includegraphics[width=0.98\linewidth]{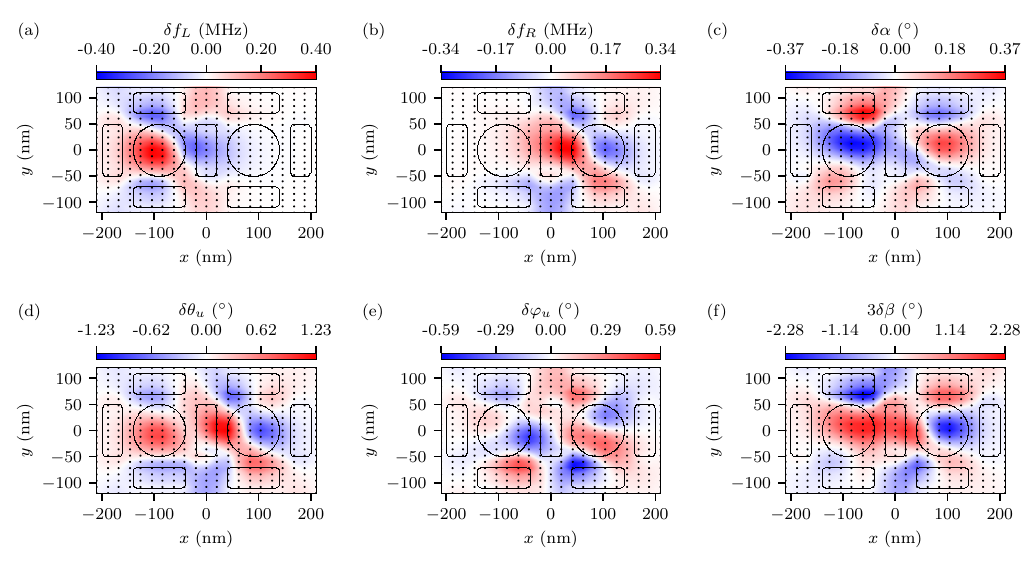}
    \caption{Variations (a) $\delta f_L=f_L-f_{L0}$, (b) $\delta f_R=f_R-f_{R0}$, (c) $\delta\alpha=\alpha-\alpha_0$, (d) $\delta\theta_u=\theta_u-\theta_{u0}$, (e) $\delta\varphi_u=\varphi_u-\varphi_{u0}$ and (f) $N_\mathrm{hop}\delta\beta$ with $\delta\beta=\beta-\beta_0$ as a function of the position of a dipole $\vec{p}=4\,e\text{.nm}\,\vec{y}$ at the GeSi/Al$_2$O$_3$ interface. The sampled dipole positions are marked by the black dots. The dark lines outline the position of the gates. The hopping parameters are the same as in Fig.~\ref{fig:pi-rot-dipoles}.}
    \label{fig:pi-rot-param-dipoles}
\end{figure*}

We consider a $\pi$ rotation around an in-plane axis achieved in $N_\text{hop}=3$ hops at $t_c=107$\,$\mu$eV ($\beta_0=2\pi-\pi/3$ and $\theta_{u0}=\pi/2$ in the pristine device with $t_\text{hop}=2$\,ns, $\tilde{t}_L=6.76$\,ns, and $\tilde{t}_R=13.05$\,ns). We solve the TDSE in a basis of $N=96$ states computed in the pristine DQD \footnote{We have increased $N$ with respect to Section~\ref{sec:results} to converge the effects of the charges and dipoles on the pristine wave functions.}. The infidelities $1-\mathcal{F}_p$ and $1-\mathcal{F}_d$ are plotted in Fig.~\ref{fig:pi-rot-charges} as a function of the position of a charge, and in Fig.~\ref{fig:pi-rot-dipoles} as a function of the position of a dipole $\vec{p}=4\,e\text{.nm}\,\vec{y}$ at the GeSi/Al$_2$O$_3$ interface. Maps of the variations of $f_L$ and $f_R$, and of the angles $\alpha$, $\beta$, $\theta_u$ and $\varphi_u$ are also plotted in Fig.~\ref{fig:pi-rot-param-charges} for charges, and in Fig.~\ref{fig:pi-rot-param-dipoles} for dipoles. Note that there is no symmetry plane in these maps as the magnetic field $\vec{B}$ is oriented along $\vec{x}+\vec{y}$.

As expected, the fidelities are, on average, far worse for charges than for dipoles (whose field is much shorter ranged). The infidelity $1-\mathcal{F}_p$ (at worst $7.40\%$ for charges and $0.09\%$ for dipoles) is also much larger than $1-\mathcal{F}_d$ ($<4.56\%$ for charges and $<0.05\%$ for dipoles). The leakage $\mathcal{L}$, which characterizes the mismatch between the computational subspaces of the pristine and defective DQDs, indeed reaches $5.87\%$ for charges and $0.05\%$ for dipoles. It is thus the main contribution to $1-\mathcal{F}_p$. The fluctuators (in particular the charges) located around the left dot promote leakage (and limit $\mathcal{F}_p$) as the computational subspace is defined in that dot. The maps of $1-\mathcal{F}_d$ are more balanced ($\mathcal{F}_p$ and $\mathcal{F}_d$ differing mostly in the left dot). The most detrimental charges and dipoles lie around the central barrier bate $B$, where they can have impact on both dots. Charges and dipoles below the edges of the gates or in between the gates tend to have more impact on $\mathcal{F}_d$ as they are less screened locally by the metals. Nevertheless, the far field of a point charge screened by an array of metal gates is dipolar, while the far field of an in-plane dipole is quadrupolar \cite{Martinez2022,Martinez24}. The electric field of remote charges (resp. dipoles) located at a distance $r$ beyond the nearest neighbor gates thus decreases as $1/r^3$ (resp. $1/r^4$). The infidelities, which scale as the square of the coupling strength to lowest order in perturbation \cite{Messiah61}, are therefore expected to decrease at least as fast as $1/r^6$ (resp. $1/r^8$) \footnote{We assume here that the qubit couples to the gradient (electric field) or higher derivatives of the potential, as a uniform shift of this potential has no effect. The in-plane components of the electric field decrease even faster (as $1/r^4$ for charges and $1/r^5$ for dipoles).}. For the same reason, $1-\mathcal{F}_p$ and $1-\mathcal{F}_d$ roughly scale as $|\vec{p}|^2$ (see Appendix~\ref{app:dip-horizontal}) \cite{MRodriguez2026}.

The $U_d$ matrices are still almost unitary ($P_\text{ad}>99.9997\%$ for all charges and dipoles), which shows that the hopping remains adiabatic in charge (at least for this large $t_c$). We therefore get from Eq.~\eqref{eq:Fddec}:
\begin{equation}
    1-\mathcal{F}_d\approx\frac{3}{2}\delta\beta^2+\frac{2}{3}\left(\delta\theta_u^2+\delta\varphi_u^2\right)\,.
    \label{eq:Fddec2}    
\end{equation}
The variations of the rotation angle $\beta$ primarily result from the change of the angle $\alpha$ between the spin precession axes in the two dots. Indeed, it can be shown from Eqs.~\eqref{eq:cosbeta} and \eqref{eq:inplane} that for nominally in-plane rotations ($\theta_{u0}=\pi/2$)
\begin{equation}
    \delta\beta\approx\cos\frac{\tilde{\varphi}_{L0}}{2}\sin\alpha_0\delta\tilde{\varphi}_R-2\sin\frac{\tilde{\varphi}_{L0}}{2}\delta\alpha
    \label{eq:dalpha}
\end{equation}
where $\delta\tilde{\varphi}_R=2\pi\delta f_R\tilde{t}_R$. This expression is independent of the dephasing $\delta\tilde{\varphi}_L=2\pi\delta f_L\tilde{t}_L$ in the left dot. The second, $\propto\delta\alpha$ term is dominant here so that 
\begin{equation}
    \delta\beta\approx-2\sin\frac{\tilde{\varphi}_{L0}}{2}\delta\alpha\approx -1.74\delta\alpha
\end{equation}
for a single hop. Nevertheless, the error accumulates over successive hops ($N_\text{hop}\delta\beta\approx-5.23\delta\alpha$ on Fig.~\ref{fig:pi-rot-param-charges}f and Fig.~\ref{fig:pi-rot-param-dipoles}f). It may, therefore, be desirable to minimize the number of hops $N_\text{hop}$ in the presence of noise (see Appendix~\ref{app:nhops} for a quantitative discussion). The fluctuations $\delta\alpha$ are maximum for charges sitting on the top right of the left dot. As a matter of fact, the in-plane motion and $g$-factors $|g_{xx}|$ and $|g_{yy}|$ are pretty isotropic in $\text{QD}_L$ [see Eqs.~\eqref{eq:gmatrices}], so that its precession axis is easily destabilized by perturbations that squeeze the orbitals. The precession axis of the right dot is more robust to disorder owing to the stronger anisotropy between $|g_{xx}|$ and $|g_{yy}|$ \cite{Martinez2026b,Valvo2025}. This can in principle be mitigated by tuning the side gates to squeeze the left dot along $x$ (or by using elliptical plunger gates to do so \cite{Martinez2026b}). Unlike $\delta\beta$, the maps of $\delta\theta_u$ and $\delta\varphi_u$ are essentially ruled by dephasing (the fluctuations of $f_L$ and $f_R$, thus of $\tilde{\varphi}_L$ and $\tilde{\varphi}_R$). Indeed, for nominally in-plane rotations ($\theta_{u0}=\pi/2$),
\begin{align}
    \delta\theta_u\approx-\frac{1}{\sin\beta_0}\bigg(&\cos^2\frac{\beta_0}{2}\delta\tilde{\varphi}_L+\cos\alpha_0\delta\tilde{\varphi}_R \nonumber \\
    &-\sin\alpha_0\sin\tilde{\varphi}_{R0}\delta\alpha\bigg)\,,
    \label{eq:dthetau}    
\end{align}
We recover Eq.~\eqref{eq:dthetaudphi} when $\delta\alpha=0$. In the present case, the last term is much smaller than the first two so that the map of
\begin{align}
    \delta\theta_u&\approx 0.87 \delta\tilde{\varphi}_L+0.95\delta\tilde{\varphi}_R \nonumber \\ 
    &\approx(0.037\,\text{MHz}^{-1})\delta f_L+(0.078\,\text{MHz}^{-1})\delta f_R
\end{align}
is approximately a weighted sum of the maps of $\delta f_L$ and $\delta f_R$. The worst $\delta\theta_u$ and infidelity are, actually, slightly larger for the alternative $\pi$ rotation $\tilde{t}_L=13.64$\,ns and $\tilde{t}_R=6.95$\,ns for which $\delta\theta_u=(0.074\,\text{MHz}^{-1})\delta f_L+(0.042\,\text{MHz}^{-1})\delta f_R$, because the maximum $\delta f_L$ is larger than the maximum $\delta f_R$. As for $\varphi_u$,
\begin{equation}
    \delta\varphi_u=\delta\psi+\frac{1}{2}\delta\tilde{\varphi}_L
    \label{eq:dphiu}
\end{equation}
results from dephasing in the left dot and from the variations $\delta\psi=\psi-\psi_0$ of the azimuthal angle $\psi$ of the precession axis of $\text{QD}_R$ in the Bloch sphere of $\text{QD}_L$ ($\delta\psi$, not shown, being dominant for charges and dipoles above the right dot). To first-order in perturbation, the maps of $\delta f_L$, $\delta f_R$ and $\delta\alpha$ and $\delta\psi$ (thus those of $\delta\beta$, $\delta\theta_u$ and $\delta\varphi_u$) for dipoles are, by design, proportional to the derivative (along $y$) of the maps for charges. We analyze the impact of dipoles oriented along $x$ in Appendix~\ref{app:dip-horizontal}.

Given Eq.~\eqref{eq:Fddec2} and the maps of Figs.~\ref{fig:pi-rot-param-charges} and \ref{fig:pi-rot-param-dipoles}, the fidelity $\mathcal{F}_d$ appears mostly limited by the variations of the rotation angle $\beta$ (thus by those of the angle $\alpha$ between the Larmor vectors), especially for charges. Dephasing is not, therefore, as detrimental as in the case of the two-qubit CNOT gate discussed in Ref.~\cite{MRodriguez2026}. The Larmor frequencies are, however, $35$ to $65\times$ smaller in the present work, which should extend the dephasing times by more than one order of magnitude. The maximum drifts of the Larmor frequency of the left and right dots are actually $|\delta f_L|=3.31$\,MHz and $|\delta f_R|=2.77$\,MHz for charges, and $|\delta f_L|=0.40$\,MHz and $|\delta f_R|=0.34$\,MHz for dipoles. The corresponding phase shifts $2\pi|\delta f_L|\tilde{t}_L$ and $2\pi|\delta f_R|\tilde{t}_R$ remain, therefore, much smaller than $\pi$.

To conclude, while charge trapping/detrapping in the gate stack can significantly degrade the performances of spin manipulation by hopping, a quasi-static, bistable charge defect with a reasonable dipole in the $e$.nm range does not prevent reaching fidelities above $99.9\%$. This is made possible by the small ratio $r_\pi=2T_\pi/(T_L+T_R)$ between the $\pi$ rotation time $T_\pi$ and the average Larmor period $(T_L+T_R)/2$, which limits the impact of dephasing (that will, nevertheless, still prevail on long time scales). In the present case, this ratio is $r_\pi\simeq N_\mathrm{hop}=3$, while $r_\pi\gtrsim 50$ for conventional EDSR in single dots ($r_\pi=f_L/2\nu\simeq75$ in Ref.~\cite{Valentin25}). The fidelity of conventional EDSR in the same left dot is actually discussed in Appendix~\ref{app:EDSR}. We show, in particular, that the infidelities can be two to three orders of magnitude larger than for hopping due to the degradation of $r_\pi$.

Finally, we would like to emphasize that Eqs.~\eqref{eq:Fddec}--\eqref{eq:dphiu} can also be used to assess the effects of pulse timing or sampling errors. As an example, an arbitrary waveform generator (AWG) with a sampling rate $S$ can deliver dwell times $\tilde{t}_L$ and $\tilde{t}_R$ with a resolution $\delta t=1/(2S)$. For the present layout and bias point, this results in phase errors $|\delta\tilde{\varphi}_L|,\,|\delta\tilde{\varphi}_R|\lesssim (18^\circ/\text{ns})\delta t$, hence in errors $|\delta\beta|\lesssim(5^\circ/\text{ns})\delta t$ per hop and $|\delta\varphi_u|\lesssim(9^\circ/\text{ns})\delta t$. The error on $\theta_u$ depends on the correlations between $\delta\tilde{t}_L$ and $\delta\tilde{t}_R$: it is almost cancelled [$|\delta\theta_u|\lesssim(1^\circ/\text{ns})\delta t$] when the total duration of the sequence is fixed ($\delta\tilde{t}_L\approx-\delta\tilde{t}_R$), but can reach up to $(32^\circ/\text{ns})\delta t$ in the worst case scenario where $\delta\tilde{t}_L$ and $\delta\tilde{t}_R$ have the same sign. For $S=1$\,GS/s, the worst case fidelity of the $\pi$ pulse would thus be about $95\%$ [Eq.~\eqref{eq:Fddec}]. These are, however, systematic (not random) errors that can be accounted for in the calibration of the sequence; moreover, they can be mitigated with appropriate pulse shaping in order to finely tune the times of passage through the zero detuning point.

\section{Conclusions} 
\label{sec:conclusions}

In this work, we have investigated the dynamics of electrically driven hole-spin manipulation through hopping between neighboring quantum dots in Ge/GeSi heterostructures. Using time-dependent simulations of a realistic double quantum dot and control sequence, we have gone beyond the static description based on the gyromagnetic $g$-matrices of the individual dots introduced in Ref.~\cite{Martinez2026b}, and assessed its validity under realistic operating conditions.

Our results show that this static description provides an accurate estimate of the optimal rotation angle $\theta^\text{max}$ when the hops are adiabatic in charge but diabatic in spin. These two conditions can be reasonably met over a wide range of tunnel couplings between the dots ($t_c\gtrsim 10\,\mu$eV). However, while a larger $t_c$ promotes charge adiabaticity, it can hinder spin diabaticity by broadening the transition region --- where the precession axis switches from one quantum dot to the other --- which requires faster hops. Therefore, the maximum $t_c$ achieving good balance between charge adiabaticity and spin diabaticity can be limited by the speed of the control electronics. We have discussed how the actual rotation angle and axis depend on the hopping velocity and on the time $t_L$ and $t_R$ spent in each dot. For a given, target rotation axis, the rotation angle can be adjusted by tuning $t_L$ and $t_R$, which allows one to implement arbitrary rotations in a finite number of hops. In-plane rotations, however, call for a careful calibration of the pulse timings. These findings provide useful guidelines for designing hopping sequences and tailoring their parameters to achieve fast and deterministic spin manipulation.

We have also investigated the impact of slow, quasi-static charge noise associated with charge trapping and motion at the GeSi/gate-stack interface. The fidelity of the spin manipulation can be significantly degraded by charge trapping in the vicinity of the dots; but fidelities above $99.9\%$ can still be achieved for charge motion (dipoles) in the few nanometers range. The angle between the Larmor vectors of the dots can, indeed, be slightly affected by a single charge or dipole, but at the small Larmor frequencies targeted in hopping protocols the dephasing is rather slow. This analysis provides an estimate of the robustness of the proposed manipulation scheme against realistic electrostatic fluctuations in the device environment.

More broadly, hopping-based spin manipulation combines the large electric dipole associated with interdot charge transfer with the possibility of operating at low Larmor frequencies. It therefore offers an attractive alternative to conventional electric-dipole spin resonance for the electrical control of Ge/GeSi hole-spin qubits. Our results contribute to establishing the dynamical and noise-related requirements for implementing this approach in sparse quantum-dot architectures, where fast single-qubit operations are performed by shuttling holes between neighboring dots.

\section*{Acknowledgments}

We thank Mauricio J. Rodr{\'i}guez and Esteban A. Rodr{\'i}guez-Mena for fruitful discussions. This work was supported by the ``France 2030'' program (PEPR PRESQUILE-ANR-22-PETQ-0002), and co‑funded by the European Union’s Chips Joint Undertaking (Chips JU) under grant agreement No. 101288553 SPINS.

\appendix

\section{Model}
\label{app:model}

The physics of the DQD can be captured by a minimal Hamiltonian in a $\{\ket{L\uparrow},\ket{L\downarrow},\ket{R\uparrow},\ket{R\downarrow}\}$ basis set for the left ($L$) and right ($R$) dot spin orbitals \cite{Benito2017,yu2022strong,Rodriguezmena2025,Kalo2026}:
\begin{equation}
    H_\mathrm{eff}=H_{LR}+H_T\,,
\end{equation}
where $H_{LR}$ is the Hamiltonian of the uncoupled left and right dots and $H_T$ is the tunneling Hamiltonian:
\begin{align}
    H_{LR}&=\frac{\varepsilon}{2}\tau_z+\frac{\mu_B}{2}\left[(\vec{\sigma}\cdot g_L\vec{B})\tau_L+(\vec{\sigma}\cdot g_R\vec{B})\tau_R\right] \nonumber \\
    H_T&=-(t_c\cos\theta_T)\tau_x-(t_c\sin\theta_T\vec{n}_T\cdot\vec{\sigma})\tau_y\,.
    \label{eq:H}
\end{align}
Here $\vec{\sigma}$ is the vector of Pauli matrices acting in the $\{\ket{\uparrow},\ket{\downarrow}\}$ subspace of each dot, and $\tau_\alpha$ are the Pauli matrices acting in the $\{\ket{L},\ket{R}\}$ subspace, with $\tau_{L,R}=\tfrac{1}{2}(\tau_0\pm\tau_z)$ and $\tau_0$ the identity. The uncoupled left and right dots are characterized by their detuning energy $\varepsilon$ and by their gyromagnetic $g$-matrices $g_L$ and $g_R$~\cite{Venitucci18}. The spin thus precesses around the axis $\vec{f}_{L,R}=\mu_B g_{L,R}\vec{B}/h$ (at frequency $f_{L,R}=|\vec{f}_{L,R}|$) in the Bloch spheres of the left and right dots. The tunneling Hamiltonian $H_\mathrm{T}$ features a spin-conserving $\propto\tau_x$ term and a spin-flipping $\propto\tau_y$ term (which rotates the spin of a hole tunneling from left to right by an angle $2\theta_T$ about the vector $\vec{n}_T$). The effects of spin-orbit interactions are distributed between $g_L$, $g_R$, $\theta_T$ and $\vec{n}_T$, which have, however, no clear physical interpretation if the $\{\ket{\uparrow},\ket{\downarrow}\}$ basis sets are chosen arbitrarily. If these basis sets are designed so that $\ket{\uparrow}$ tends to a pure $j_z=+3/2$ state, and $\ket{\downarrow}$ to a pure $j_z=-3/2$ state when the heavy-hole/light-hole mixing is switched off, then $\theta_T\equiv\theta_\mathrm{so}$ and $\vec{n}_T\equiv\vec{n}_\mathrm{so}$ are the spin-orbit angle and vector characteristic of tunneling Rashba and Dresselhaus interactions \cite{Kloeffel11,Kloeffel18,Marcellina17,Terrazos21,Bosco21b,Rodriguez2023} (here $j_z$ is the angular momentum of the hole Bloch functions along $z=[001]$).

Nevertheless, the tunneling block can always be made diagonal ($H_T\to-t_c\tau_x$) by a rotation to the ``spin-orbit frame'' $H\to P^\dagger HP$ with $P=\exp[-i\theta_T\tau_z\,\vec{n}_T\cdot\vec{\sigma}/2]$ \cite{Geyer24,MRodriguez2025}. This transforms the basis states into $\{\ket{L\uparrow^\prime},\ket{L\downarrow^\prime},\ket{R\uparrow^\prime},\ket{R\downarrow^\prime}\}$ and the matrices $g_{L/R}$ into:
\begin{subequations}
\label{eq:SOframe}
\begin{align}
    g_L^\prime&={\cal R}_{\vec{n}_T}(-\theta_T)g_L \\
    g_R^\prime&={\cal R}_{\vec{n}_T}(+\theta_T)g_R\,,
\end{align}
\end{subequations}
where ${\cal R}_{\vec{n}}(\theta)$ is the real space rotation of angle $\theta$ around $\vec{n}$. In this spin-orbit frame, the tunneling Hamiltonian connects the $\ket{\uparrow^\prime}$ states (and the $\ket{\downarrow^\prime}$ states) of both dots. A diabatic-in-spin hop from the left to the right dot therefore transforms $\ket{L\uparrow^\prime}$ into $\ket{R\uparrow^\prime}$, and $\ket{L\downarrow^\prime}$ into $\ket{R\downarrow^\prime}$. The spin, which was precessing around the axis $\vec{f}_L^\prime=\mu_B g_L^\prime\vec{B}/h$, now precesses around $\vec{f}_R^\prime=\mu_B g_R^\prime\vec{B}/h$. As explained in the main text, an ideal back-and-forth shuttle such that the spin makes half a precession in each dot results in a rotation of the spin by an angle $2\alpha^\prime$ around an axis of the equatorial plane of the Bloch sphere of the left dot, with:
\begin{equation}
    \cos\alpha^\prime=\frac{\vec{f}_L^\prime\cdot\vec{f}_R^\prime}{|\vec{f}_L^\prime||\vec{f}_R^\prime|}\,.
    \label{eq:alphaapp}
\end{equation}
In the main text, we have dropped the primes for simplicity.

This model has a few limitations: it does not account for the dependence of the $g$-matrices and tunnel coupling on detuning (all parameters being usually fitted at zero detuning), nor for the dependence of $H_T$ on magnetic field (magneto-tunneling \cite{Rodriguezmena2025}). These corrections arise from the coupling with higher-lying excitations outside the $\{\ket{L\uparrow},\ket{L\downarrow},\ket{R\uparrow},\ket{R\downarrow}\}$ subspace. 

We may extract $\alpha$ (subject to these limitations) by fitting the Hamiltonian $H(\delta V_d)$ numerically computed in the minimal $N=4$ basis set to Eq.~\eqref{eq:H}, then switching to the spin-orbit frame to use Eq.~\eqref{eq:alphaapp}. In practice, we proceed differently. We transform the orbitals $\{\ket{R\uparrow},\ket{R\downarrow}\}$ of the right dot into orbitals $\{\ket{R\uparrow^\prime},\ket{R\downarrow^\prime}\}$ such that $\braket{R\uparrow^\prime|L\downarrow}=\braket{R\downarrow^\prime|L\uparrow}=0$ while $\mathrm{Re}\,\braket{R\uparrow^\prime|L\uparrow}$ and $\mathrm{Re}\,\braket{R\downarrow^\prime|L\downarrow}$ are maximum. Since tunneling Rashba and Dresselhaus interactions are expected to be small in Ge heterostructures grown on GeSi due to the large heavy-hole/light-hole bandgap opened by biaxial strains \cite{Marcellina17,Terrazos21,Bosco21b,Rodriguez2023,MRodriguez2025}, we assume that hopping preserves the physical spin, and therefore that $\ket{L\uparrow}$ tunnels to $\ket{R\uparrow^\prime}$, while $\ket{L\downarrow}$ tunnels to $\ket{R\downarrow^\prime}$ (and vice-versa). The above conditions are met by the transformation $\ket{R\uparrow^\prime}=T_{11}\ket{R\uparrow}+T_{12}\ket{R\downarrow}$ and $\ket{R\downarrow^\prime}=T_{21}\ket{R\uparrow}+T_{22}\ket{R\downarrow}$, where \cite{Martinez2026b}
\begin{equation}
T={\cal N}\begin{pmatrix}
  \braket{R\uparrow|L\uparrow}   & \braket{R\downarrow|L\uparrow} \\
  \braket{R\uparrow|L\downarrow} & \braket{R\downarrow|L\downarrow}
  \end{pmatrix}
\end{equation}
and
\begin{subequations}
\begin{align}
{\cal N}^{-2}&=|\braket{R\uparrow|L\uparrow}|^2+|\braket{R\downarrow|L\uparrow}|^2 \\
          &=|\braket{R\uparrow|L\downarrow}|^2+|\braket{R\downarrow|L\downarrow}|^2\,.
\end{align}
\end{subequations}
The transformation $T$ is always unitary if $\{\ket{L\uparrow},\ket{L\downarrow}\}$ and $\{\ket{R\uparrow},\ket{R\downarrow}\}$ are both Kramers pairs. We shift the orbitals of the left and right dots so that they have the same average position before computing the $T$ matrix, but the latter is weakly dependent on the overlap between the $L$ and $R$ envelopes.

With these assumptions, the angle $\alpha$ between the precession axes of $\text{QD}_L$ and $\text{QD}_R$ can be calculated with Eqs.~\eqref{eq:cosalpha} and \eqref{eq:gmatrix} using the $g$ matrices $g_L$ computed in the $\{\ket{L\uparrow},\ket{L\downarrow}\}$ basis set and $g_R$ computed in the ``aligned'' $\{\ket{R\uparrow^\prime},\ket{R\downarrow^\prime}\}$ basis set. With respect to Eqs.~\eqref{eq:H} and \eqref{eq:SOframe}, this procedure completely neglects Rashba and Dresselhaus spin-orbit interactions, but accounts for the dependence of the $g$-matrices on detuning (since $g_L$ and $g_R$ can be computed at the left and right dot detunings in a non-minimal, converged $N>4$ basis set). All angles $\alpha$ reported in this work are calculated that way. We have verified on pairs of quantum dots with different squeezings or disorders \cite{Martinez2026b} that they match the outcome of time-dependent simulations.

\section{Fidelities for dipoles along $x$}
\label{app:dip-horizontal}

\begin{figure}
    \centering
    \includegraphics[width=0.98\linewidth]{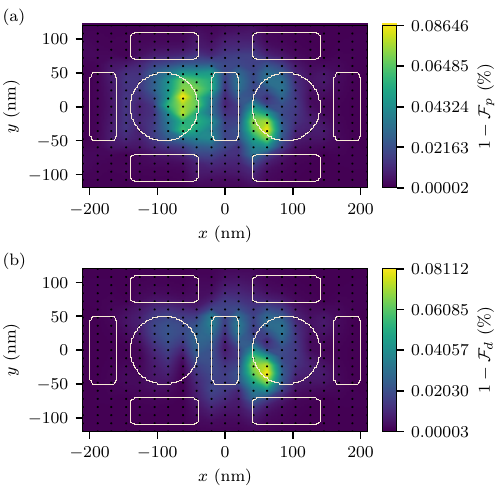}
    \caption{Infidelities (a) $1-\mathcal{F}_p$ and (b) $1-\mathcal{F}_d$ of a $\pi$ pulse as a function of the position of a dipole $\vec{p}=4\,e\text{.nm}\,\vec{x}$ at the GeSi/Al$_2$O$_3$ interface ($t_c=107$\,$\mu$eV, $N_\text{hop}=3$, $t_\mathrm{hop}=2$\,ns, $\tilde{t}_L=6.76$\,ns and $\tilde{t}_R=13.05$\,ns). The sampled dipole positions are marked by the black dots. The white lines outline the position of the gates.}
    \label{fig:pi-rot-dipolesx}
\end{figure}

In this appendix, we compare the fidelities for dipoles oriented along ($\vec{p}\parallel\vec{x}$) and perpendicular to ($\vec{p}\parallel\vec{y}$) the tunneling axis.

We plot in Fig.~\ref{fig:pi-rot-dipolesx} the fidelities calculated for dipoles $\vec{p}=4\,e\text{.nm}\,\vec{x}$ at the GeSi/Al$_2$O$_3$ interface (same hopping parameters as for dipoles $\vec{p}=4\,e\text{.nm}\,\vec{y}$ in Fig.~\ref{fig:pi-rot-dipoles}). The maps of the corresponding $\delta f_L$, $\delta f_R$, $\delta\alpha$, $\delta\beta$, $\delta\theta_u$ and $\delta\varphi_u$, not reported here, are roughly proportional to the derivatives of the maps for charges (Fig.~\ref{fig:pi-rot-param-charges}) along $x$.

The magnitude of $1-\mathcal{F}_p$ is comparable for both orientations, but the worst infidelity $1-\mathcal{F}_d$ is about twice as large for dipoles along $\vec{x}$. There is indeed a ``hot spot'' on the bottom left of the right dot. Quite generally, $1-\mathcal{F}_d$ is larger around the barrier gate $B$.

\begin{figure}
    \centering
    \includegraphics[width=0.98\linewidth]{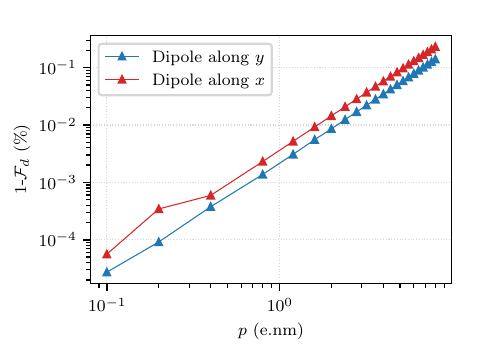}
    \caption{Infidelity $1-\mathcal{F}_d$ of a $\pi$ pulse as a function of the strength $p$ of a dipole located above the right dot at $(x=42\,\text{nm},y=-12\,\text{nm})$, and oriented either along $x$ (red) or $y$ (blue).}
    \label{fig:pi-rot-strength}
\end{figure}

We also plot in Fig.~\ref{fig:pi-rot-strength} the infidelity of the dipoles $\vec{p}=p\vec{x}$ and $\vec{p}=p\vec{y}$ located at $(x=42\,\text{nm},y=-12\,\text{nm})$ as a function of their strength $p$. As expected from the lowest order Dyson expansion of the evolution operator \cite{Messiah61}, $1-\mathcal{F}_d\propto p^2$ over a wide range of $p$.

\section{Dependence of the fidelity on the number of hops}
\label{app:nhops}

In this appendix, we illustrate the dependence of the fidelity $F_d$ of a $\pi$ pulse on the number of hops $N_\text{hop}$. For each target $N_\text{hop}$, we adjust $\tilde{t}_L$ and $\tilde{t}_R$ in the pristine device so that $\beta_0=2\pi-\pi/N_\text{hop}$ (see Table~\ref{tab:tltr}). We then compute the fidelity of the $\pi$ pulse perturbed by a test charge with respect to the operation $U_0(N_\text{hop})$ in the pristine device \footnote{The in-plane axis of rotation has not been corrected here and thus depends on $N_\text{hop}$.}. 

\begin{table}[t]
  \centering
  \begin{tabular}{crr}
  \toprule
  \rule{0pt}{2.5ex} $N_{\text{hop}}$ & $\tilde{t}_L$ (ns) & $\tilde{t}_R$ (ns) \\ 
  \hline  
    3 & 6.76 & 13.05  \\ 
    4 & 4.41 & 15.39  \\ 
    5 & 3.39 & 16.51  \\ 
    6 & 2.79 & 17.20  \\ 
    7 & 2.37 & 17.68  \\
    \botrule
  \end{tabular}
  \caption{Dwell times $\tilde{t}_L$ and $\tilde{t}_R$ needed to perform a $\pi$ pulse as a function of the number of hops $N_{\text{hop}}$, for $t_{\text{hop}}=2$\,ns. The bias point is the same as in Figs.~\ref{fig:pi-rot-charges} and \ref{fig:pi-rot-dipoles}.}
  \label{tab:tltr}  
\end{table}

\begin{figure}
    \centering
    \includegraphics[width=0.98\linewidth]{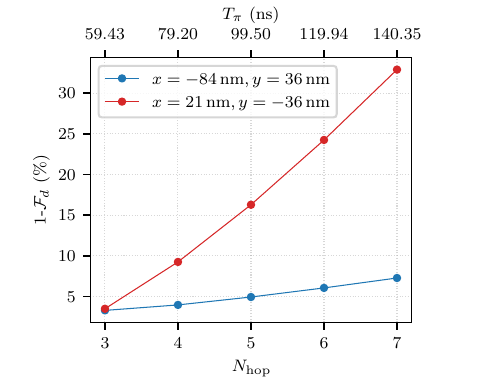}
    \caption{Infidelity $1-\mathcal{F}_d$ as a function of the number of hops $N_\text{hop}$ used to perform a $\pi$ pulse in the presence of a charge above the left dot [$(x=-84\,\text{nm},y=36\,\text{nm})$] or right dot [$(x=21\,\text{nm},y=-36\,\text{nm})$]. The total $\pi$ pulse time $T_\pi$ is given as a secondary axis. The bias point is the same as in Figs.~\ref{fig:pi-rot-charges} and \ref{fig:pi-rot-dipoles}.}
    \label{fig:pi-rot-nhops}
\end{figure}

The infidelity $1-\mathcal{F}_d$ is plotted as a function of $N_\mathrm{hop}$ in Fig.~\ref{fig:pi-rot-nhops}, for two different test charges at the GeSi/Al$_2$O$_3$ interface. The total $\pi$ pulse time $T_\pi\approx(20N_\text{hop})$\,ns is given as a secondary axis. Indeed, the duration of a single back-and-forth hop is roughly independent of $\beta_0$ here as the Larmor frequencies of the two dots are very close, so that the slope of the red lines of Fig.~\ref{fig:rot-clean} is, on average, approximately $-1$ [$\tilde{t}_L+\tilde{t}_R\approx (T_L+T_R)/2$]. The duration of a back-and-forth hop would, nevertheless, show a stronger dependence on $N_\text{hop}$ if $f_{L0}$ and $f_{R0}$ were significantly different.

The infidelity increases steadily with the number of hops. A quick look at Eq.~\eqref{eq:Fddec} suggests that $1-\mathcal{F}_d\propto N_\text{hop}^2$; however this overlooks the dependence of $\delta\beta$, $\delta\theta_u$ and $\delta\varphi_u$ on $N_\text{hop}$ as the phases $\tilde{\varphi}_{L0}$ and $\tilde{\varphi}_{R0}$ are different [see Eqs.~\eqref{eq:dalpha}--\eqref{eq:dphiu}]. The contribution $-2N_\text{hop}\sin(\tilde{\varphi}_{L0}/2)\delta\alpha$ to $N_\text{hop}\delta\beta$ is, actually, almost independent of $N_\text{hop}$, but $\delta\beta$ and $\delta\theta_u$ become more reliant on the dephasing $\delta\tilde{\varphi}_R$ in the right dot as $N_\text{hop}$ increases and $\beta_0$ decreases. This is why the fidelity gets much more degraded by the charge above the right dot. The net behavior of $1-\mathcal{F}_d$ is, practically, roughly linear in $N_\text{hop}$. Nevertheless, increasing $N_\text{hop}$ is clearly detrimental, as expected since this extends the manipulation time $T_\pi$.

\section{Fidelity of conventional EDSR in the left dot}
\label{app:EDSR}

In this appendix, we discuss the fidelity of conventional EDSR in the left dot in the presence of a dipole at the GeSi/Al$_2$O$_3$ interface. We start from the same bias point as in Section~\ref{sec:noise} and drive the left dot with a sinusoidal radio-frequency (RF) signal resonant with the Larmor frequency $f_{L0}$ of the pristine device. This RF signal is applied to the side gate $L$, which is more efficient than the plunger gate $P_L$ \cite{martinez2022hole,Abadillo2023,Valentin25}. We aim to adjust the amplitude $V_\text{RF}$ of the RF signal to perform a $\pi$ pulse in a time $T_\pi\approx 60$\,ns comparable to the hopping protocol. 

\begin{figure}
    \centering
    \includegraphics[width=0.98\linewidth]{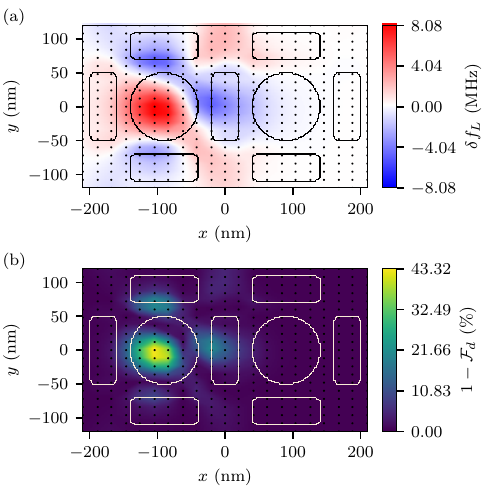}
    \caption{(a) Variations $\delta f_L=f_L-f_{L0}$ and (b) infidelity $1-\mathcal{F}_d$ of a $\pi$ pulse as a function of the position of a dipole $\vec{p}=4\,e\text{.nm}\,\vec{y}$ at the GeSi/Al$_2$O$_3$ interface, for conventional, single-dot EDSR. The left dot is driven with a RF signal on the $L$ side gate, with frequency $f_{L0}$ and amplitude $V_\text{RF}=5.1$\,mV such that $T_\pi\approx 60$\,ns in the pristine device as for hopping. The magnetic field $B=0.5$\,T along $\vec{x}+\vec{y}$ is, however, different (otherwise $V_\text{RF}\propto 1/B$ would be unreasonable). The bias point is the same as in Fig.~\ref{fig:pi-rot-dipoles}.}
    \label{fig:edsr-dipoles}
\end{figure}

Nevertheless, we need to increase the magnetic field amplitude to reach the target Rabi frequency $\nu=1/(2T_\pi)\approx 8.4$\,MHz with a reasonable $V_\text{RF}$. As discussed in the main text, the effects of spin-orbit coupling are much weaker in conventional EDSR because the motion of the hole is far less extensive than with hopping. This can only be compensated by an increase of the magnetic field as these effects also scale with $B$ (because time-reversal symmetry must be broken to couple the spin to the RF field) \cite{Rashba03,Kato03,Golovach06,Venitucci18}. We set, therefore, $B=0.5$\,T so that $f_L=1$\,GHz and $T_\pi=59.62$\,ns at $V_\text{RF}=5.1$\,mV. The product $r_\pi=f_L T_\pi$ is therefore about 60.

The infidelity $1-\mathcal{F}_d$ of the $\pi$ pulse is plotted in Fig.~\ref{fig:edsr-dipoles} as a function of the position of a dipole $\vec{p}=4\,e\text{.nm}\,\vec{y}$ at the GeSi/Al$_2$O$_3$ interface, together with a map of the Larmor frequency shift $\delta f_L=f_L-f_{L0}$. The worst infidelity is almost three orders of magnitude larger than for manipulation by hopping (Fig.~\ref{fig:pi-rot-dipoles}). The infidelity is most significant for dipoles below and around the left dot and is proportional to the square of $\delta f_L$ (for small $\delta f_L\ll\nu$). As expected, the map of $\delta f_L$ is qualitatively similar to Fig.~\ref{fig:pi-rot-param-dipoles}a, but is twenty times larger (the ratio of magnetic fields). The driving RF signal can thus get detuned from the Larmor frequency of the disordered dots by a significant fraction of the Rabi frequency. In the rotating frame of the drive or pristine device, this moves the rotation axis out-of-plane by $\delta\theta_u\approx-\delta f_L/\nu\approx-2\delta f_LT_\pi$ and shifts the rotation angle by $\delta\beta\approx\delta f_L^2/2\nu^2\approx 2\pi\delta f_L^2T_\pi^2$ (to lowest order in $\delta f_L/\nu$). For manipulation by hopping $\delta\theta_u$ is also approximately $\propto\delta f_LT_\pi,\delta f_RT_\pi$ (see section \ref{sec:noise} \footnote{These relations were established in the lab frame, but also hold in the rotating frame in the present case.}), but $\delta f_{L/R}$ is $20\times$ smaller (or, at the same magnetic field for both hopping and EDSR, $T_\pi$ is $20\times$ shorter). The dephasing $2\pi|\delta f_L|T_\pi$ accumulated during the $\pi$ pulse can actually be as large as $\approx\pi$ in conventional EDSR.

As discussed in reference \cite{MRodriguez2026}, the capture or motion of a charge in the vicinity of a Ge/GeSi quantum dot typically disrupts conventional EDSR manipulation within that dot. Manipulation by hopping is more robust owing to shorter manipulation times. Nevertheless, although the error on single operations is substantially lower, dephasing accumulates over time, eventually compromising the fidelity of long sequences of operations.

\bibliography{var}

\end{document}